\documentclass[aps,prb,reprint,superscriptaddress,floatfix]{revtex4-2}
\usepackage{graphicx}
\usepackage[colorlinks=true,linkcolor=blue,citecolor=blue,urlcolor=blue]{hyperref}
\usepackage{amsmath}
\usepackage{amssymb}
\usepackage{xcolor}

\newcommand{\VEC}[1]{\mathbf{#1}}
\newcommand{\Jp}{J_\perp}

\begin{document}

\title{Tilted antiferromagnetic skyrmion tubes in fcc-stacked multilayers: a minimal spin model}

\author{Selcuk S\"ozeri}
\affiliation{Institute of Physics and Halle-Berlin-Regensburg Cluster of Excellence CCE, Martin Luther University Halle-Wittenberg, 06099 Halle, Germany}
\affiliation{Faculty of Physics, University of Duisburg-Essen and CENIDE, 47053 Duisburg, Germany}
\author{Samir Lounis}
\affiliation{Institute of Physics and Halle-Berlin-Regensburg Cluster of Excellence CCE, Martin Luther University Halle-Wittenberg, 06099 Halle, Germany}
\date{\today}

\begin{abstract}
Intrinsic antiferromagnetic (AFM) skyrmions combine the appeal of skyrmions with the absence of stray fields and of a skyrmion Hall effect, but so far they have been explored in single magnetic layers. Real antiferromagnets, however, consist of many layers. Here we ask what becomes of the AFM skyrmion of a row-wise antiferromagnetic (RW-AFM) triangular layer once such layers are stacked in face-centered cubic order. The key ingredient is geometric frustration: every spin couples to a triangle of spins in the next layer, so that the interlayer exchange $J_\perp$ can never satisfy all of its bonds. It merely locks the registry of neighboring layers and, when it becomes too strong, turns the RW-AFM order into a spin spiral. Using atomistic spin simulations, we show that this frustration shapes the AFM skyrmion in an unexpected way. The skyrmion survives only as a tube through the whole film, and this tube is not straight: it is tilted by about $35^\circ$, following a chain of interlayer bonds. The tubes are stable in a window of the Dzyaloshinskii--Moriya interaction that widens with the coupling and closes where the domain wall surrounding the tube loses its energy. Whether the layers stack ferromagnetically or antiferromagnetically cannot be seen at zero field, but a magnetic field along the easy axis reveals it: ferromagnetically stacked tubes expand at moderate fields, whereas antiferromagnetically stacked ones remain compact up to the highest fields studied, in a background that cants but never flops. With two skyrmions per layer, finally, the film hosts interchained tubes at weak and concentric tubes at strong coupling, with a crossover that separates bulk and surface contributions.
\end{abstract}

\maketitle

\section{Introduction}\label{sec:intro}

Magnetic skyrmions are topologically nontrivial spin textures that were first predicted in chiral magnets~\cite{Bogdanov1994,Roessler2006}. They were observed in bulk B20 compounds~\cite{Muehlbauer2009,Yu2010} and later also in ultrathin films~\cite{Heinze2011,Romming2013,Dupe2014}. Owing to their small size and stability, skyrmions are considered promising information carriers~\cite{Nagaosa2013,Fert2013,Fert2017,Bogdanov2020,Goebel2021}. In ferromagnets, however, they have one important drawback: the Magnus force pushes them away from the direction of the current, which is known as the skyrmion Hall effect~\cite{Jiang2017}. Antiferromagnetic (AFM) skyrmions are free of this drawback. They move parallel to the current, produce no stray field and are robust against external fields~\cite{Barker2016,Zhang2016AFMsk,Velkov2016,Jin2016,Akosa2018,Gomonay2018}. So far, AFM skyrmions have mostly been realized in synthetic antiferromagnets~\cite{Legrand2020,Dohi2019,Juge2022}, while intrinsic AFM textures were reported in MnSc$_2$S$_4$~\cite{Gao2020} and $\alpha$-Fe$_2$O$_3$~\cite{Jani2021}.

Intrinsic AFM skyrmions were predicted for a row-wise antiferromagnetic (RW-AFM) Cr monolayer on PdFe/Ir(111)~\cite{Aldarawsheh:963986}. In subsequent work, the minimal ingredients for their stabilization on a triangular lattice were identified~\cite{Aldarawsheh2023model}: Heisenberg exchange up to the third nearest neighbor (n.n.), a Dzyaloshinskii--Moriya interaction (DMI)~\cite{DZYALOSHINSKY1958241,PhysRev.120.91} between third n.n.\ and a uniaxial anisotropy. In this picture, the RW-AFM state splits into sublattices that are ferromagnetically coupled by $J_3$. Each of these sublattices can host a ferromagnetic skyrmion, and the interpenetrating sublattice skyrmions together form the AFM skyrmion. RW-AFM order on triangular lattices has been observed experimentally, e.g., in Mn on Re(0001)~\cite{Paper_Mn_RE_0001,Spethmann2021}, and frustrated triangular antiferromagnets are known to host a variety of AFM skyrmion crystals and spiral states~\cite{Rosales2015,Goebel2017,Fang2021,Mohylna2022,AMAL_Multimeronic_2023}.

All of these studies, however, are restricted to a single magnetic layer, while real antiferromagnets are bulk crystals or films of many layers. For ferromagnets it has long been clear that the third dimension changes the picture qualitatively: skyrmions extend into strings or tubes, whose three-dimensional shape has since been imaged directly~\cite{Birch2020,Seki2022,Wolf2022}, they unwind through Bloch points~\cite{Milde2013}, and they may even terminate inside the film as chiral bobbers~\cite{Rybakov2015,Zheng2018}. For intrinsic AFM skyrmions no comparable picture exists. In particular, it is unclear how an interlayer coupling acts on a texture whose very existence rests on a frustrated in-plane order.

Here we take the step from the monolayer to the film. We extend the model of Ref.~\cite{Aldarawsheh2023model} to $N$ RW-AFM layers in fcc (ABC) stacking and study it with atomistic spin simulations. The fcc geometry adds a twist that is easy to overlook: the interlayer exchange is itself frustrated. Each spin couples to a triangle of spins in the adjacent layer, and in the RW-AFM state these three bonds can never be satisfied at the same time. The interlayer coupling therefore does little more than lock the registry of neighboring layers, and if it becomes too strong it destroys the RW-AFM order altogether. This frustration is the thread that runs through the paper, and it shows up in three ways. First, it shapes the skyrmion. In coupled films, AFM skyrmions exist only as tubes through all layers, unless the DMI resides in a single layer of a thick, weakly coupled film, and these tubes are tilted by about $35^\circ$, because the frustrated coupling favors a lateral displacement between neighboring layers. Second, it hides the sign of the coupling. Ferromagnetic and antiferromagnetic stacking give exactly the same energy landscape at zero field, a direct consequence of a gauge symmetry, yet they respond very differently to a magnetic field: only ferromagnetically stacked tubes expand, at $8$--$12$~T, whereas antiferromagnetically stacked ones stay compact up to the highest fields studied. Third, it creates a new two-skyrmion state, a concentric tube without counterpart in the monolayer, which takes over from the interchained tube above a crossover coupling with a bulk and a surface contribution.

The paper is organized as follows. Section~\ref{sec:modelmethods} introduces the model and the simulation methods. In Sec.~\ref{sec:results} we first discuss how the interlayer coupling acts on the RW-AFM state and on its phase diagram, then follow a single AFM skyrmion tube through the film, its stability and its response to a magnetic field, and finally turn to two skyrmions per layer. Section~\ref{sec:concl} summarizes our results.

\section{Model and methods}\label{sec:modelmethods}

\subsection{Spin Hamiltonian}\label{sec:model}

\begin{figure*}[tp]
\includegraphics[width=\textwidth]{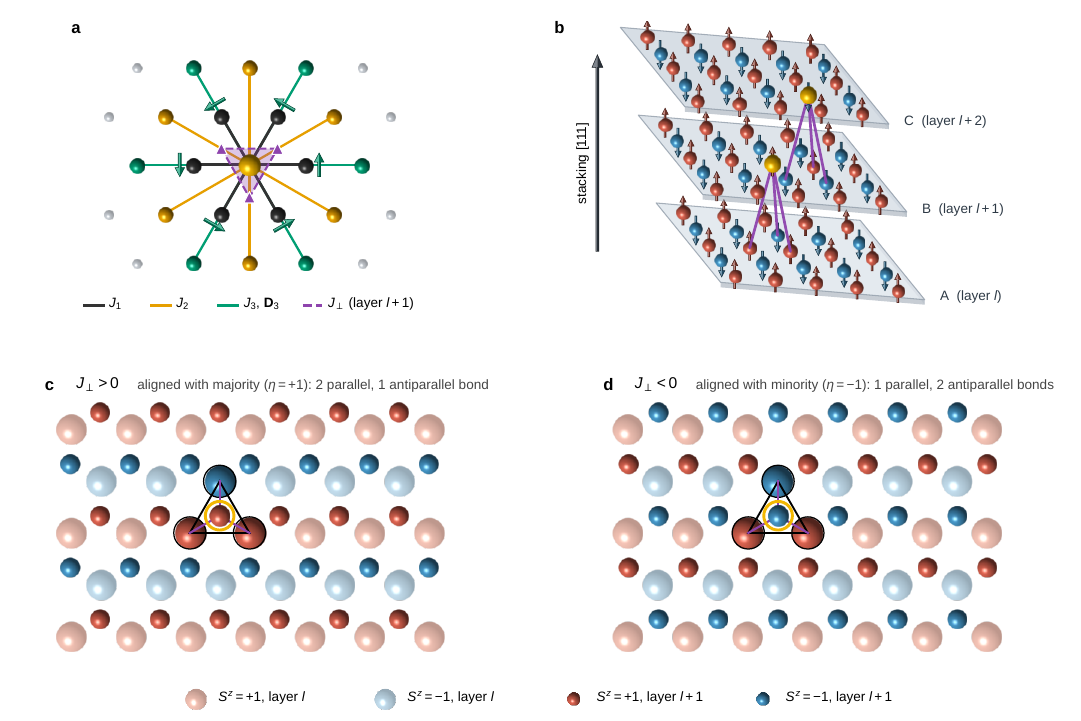}
\caption{\textbf{Model and interlayer registry.} \textbf{a},~In-plane interactions $J_1$, $J_2$, $J_3$ of a spin (yellow) and DMI vectors on the third-neighbor bonds; the shaded triangle marks the three partners in the adjacent layer coupled by $J_\perp$. \textbf{b},~fcc(111) ABC stacking of three RW-AFM layers (red/blue: $S^z=\pm1$). \textbf{c},\textbf{d},~Interlayer registry: every spin of layer $l+1$ (yellow ring) couples to a triangle of layer $l$ with two spins of one sign and one of the other. For $J_\perp>0$ (\textbf{c}) it aligns with the majority, for $J_\perp<0$ (\textbf{d}) with the minority (type-I order of the fcc lattice); in both cases the interlayer energy is $-2|J_\perp|$ per spin and interface.}
\label{FIG1}
\end{figure*}

We consider $N$ triangular layers $l=0,\dots,N-1$ in fcc(111) ABC stacking, i.e., every atom of layer $l\!+\!1$ sits above the center of a triangle of layer $l$ [Fig.~\ref{FIG1}b]. The magnetic moments, of magnitude $\mu_s$ and direction $\VEC{S}_i$ ($|\VEC{S}_i|=1$), are described by the Hamiltonian
\begin{equation}\label{eq:H}
\begin{aligned}
H = &\sum_{l=0}^{N-1} H_{\mathrm{2D}}^{(l)} - \Jp\sum_{l=0}^{N-2}\sum_{\langle i j\rangle_\perp} \VEC{S}_i^{(l)}\cdot\VEC{S}_j^{(l+1)}, \\
H_{\mathrm{2D}}^{(l)} = &-\sum_{n=1}^{3} J_n \sum_{\langle ij\rangle_n} \VEC{S}_i\cdot\VEC{S}_j
- \sum_{\langle ij\rangle_3}\VEC{D}_{ij}\cdot(\VEC{S}_i\times\VEC{S}_j)\\
&- K\sum_i (S_i^z)^2 - \mu_s\mu_\mathrm{B} B\sum_i S_i^z ,
\end{aligned}
\end{equation}
where every bond is counted twice. $H_{\mathrm{2D}}$ is the single-layer model of Ref.~\cite{Aldarawsheh2023model} with antiferromagnetic $J_1,J_2<0$ and ferromagnetic $J_3>0$, interfacial DMI $\VEC{D}_{ij}=D_3\,\hat{\VEC{z}}\times\hat{\VEC{r}}_{ij}$ between third n.n., easy-axis anisotropy $K>0$ and a field $B$ along $\hat{\VEC{z}}$. The interlayer exchange $\Jp$ couples each spin to its three nearest neighbors in the adjacent layers (shaded triangle in Fig.~\ref{FIG1}a). Unless stated otherwise we use the parameters of Ref.~\cite{Aldarawsheh2023model}, $J_2/|J_1|=-0.2$, $J_3/|J_1|=0.2$, $D_3/|J_1|=0.03$ and $K/|J_1|=0.024$, with the DMI in all layers, and vary $\Jp$ and $N$. Energies are given in units of $|J_1|$, lengths in units of the in-plane lattice constant $a$. Fields in tesla refer to $\mu_s=1\,\mu_\mathrm{B}$ and $|J_1|=1$~meV as in Ref.~\cite{Aldarawsheh2023model} ($1$~T $\hat=$ $\mu_s\mu_\mathrm{B}B/|J_1|=0.058$) and scale with $|J_1|/\mu_s$. For $N=1$ we reproduce the radius of $1.6$~nm ($R=6.0\,a$ for $a=2.715$~\AA) and obtain a collapse barrier of $0.064\,|J_1|$, close to the $0.055\,|J_1|$ of Ref.~\cite{Aldarawsheh2023model}, with very similar contributions of the individual interactions (Appendix~\ref{app:spirit}). The \textsc{Spirit} input and the bond counting are documented in Appendix~\ref{app:spirit}.

\subsection{Atomistic spin simulations}\label{sec:sim}

All simulations are performed with \textsc{Spirit}~\cite{Mueller2019a}. Metastable states are obtained with the Landau--Lifshitz--Gilbert (LLG) method of \textsc{Spirit} and relaxed until the maximum torque on any spin is below $10^{-9}$$\,|J_1|$; this strict criterion is needed because the energy depends only weakly on the skyrmion radius. By default we use the velocity-projection solver, which follows the damping torque of the LLG equation without precession and converges fastest. Boundaries are periodic in the plane and open along the stacking direction. We use $100\times100\times N$ spins for the tubes and pairs at the reference parameters, $150\times150\times N$ in a field and $250\times250\times N$ for all stability diagrams, the same box within each data set. Tubes are initialized along the stacking direction by multiplying a N\'eel skyrmion profile with the RW-AFM pattern of each layer, with the sublattice pair and sign chosen to minimize the interlayer energy. Where a state may be separated from collapse by only a small barrier, we start from relaxed configurations and integrate the LLG equation in time with the Depondt solver and damping $\alpha=1$. Selected boundaries were checked with the LBFGS solver and agree within one grid step. Since all solvers minimize the same energy with the same convergence criterion, a converged state does not depend on the solver; only the basin reached from a given initial state can. Line energies of straight domain walls are computed as described in Appendix~\ref{app:wall}. Minimum energy paths are obtained with the geodesic nudged elastic band (GNEB) method~\cite{Bessarab2015,Mueller2018} with 17--41 images and a climbing image.

\subsection{Characterization of the textures}

For a given RW-AFM domain, each layer decomposes into four interpenetrating triangular $J_3$ sublattices with lattice constant $2a$, labeled A, B (up) and C, D (down). A single AFM skyrmion consists of two ferromagnetic skyrmions of opposite polarity on one up and one down sublattice, while the other two remain collinear~\cite{Aldarawsheh2023model}. We use the sublattice-resolved topological charge $Q_l^s$, the staggered component $n_i^z=p_iS_i^z$, where $p_i=\pm1$ is the RW-AFM pattern normalized to $n^z=+1$ far from the texture, and the radius $R_l$ at which the azimuthally averaged $n^z$ of the two wound sublattices changes sign. Because the layers are laterally shifted by the stacking, we characterize the stacking by the registry parameter
\begin{equation}\label{eq:eta}
\eta_l = \frac{1}{N_\parallel}\sum_{i\in l+1}\VEC{S}^{(l+1)}_i\cdot\sum_{j\in\triangle_i}\VEC{S}^{(l)}_j ,
\end{equation}
where $\triangle_i$ are the three interlayer partners of spin $i$ and $N_\parallel$ the number of spins per layer. For a collinear RW-AFM stack $\eta_l=+1$ ($-1$) defines ferromagnetic (antiferromagnetic) stacking.

\section{Results and discussion}\label{sec:results}

We first show how $\Jp$ acts on the uniform RW-AFM stack and on its phase diagram (Secs.~\ref{sec:gs}--\ref{sec:limit}) and then follow the three consequences outlined in Sec.~\ref{sec:intro}: the structure, tilt, stability and collapse of a single AFM skyrmion tube (Secs.~\ref{sec:tubes}--\ref{sec:gneb}), the field response that distinguishes the two stackings (Sec.~\ref{sec:field}), and the concentric state formed by two skyrmions per layer (Sec.~\ref{sec:chain}).

\subsection{Frustrated interlayer coupling and registry}\label{sec:gs}

Each layer is in the RW-AFM state for the chosen parameters, with $E_{\mathrm{RW}} = 2(J_1 + J_2 - 3J_3) = -3.6\,|J_1|$ per spin compared to $-1.2\,|J_1|$ for the $120^\circ$ N\'eel state. In the fcc stacking every spin of layer $l+1$ couples to a triangle of layer $l$, and in any RW-AFM domain this triangle contains two parallel and one antiparallel spin. The interlayer exchange field therefore has the magnitude $2|\Jp|$ instead of $6|\Jp|$: $\Jp$ cannot satisfy all interlayer bonds and only selects the registry, alignment with the majority for $\Jp>0$ and with the minority for $\Jp<0$ [Fig.~\ref{FIG1}c,d]. Both registries gain the same energy, $-2|\Jp|$ per spin and interface. Layers with different RW-AFM domains would lose this energy, so that the domain is locked throughout the film. Depending on the domain, the preferred registry for $\Jp>0$ can correspond to identical or to inverted patterns of adjacent layers at the same cell index; ``ferromagnetic'' and ``antiferromagnetic'' stacking therefore always refer to $\eta_l$ of Eq.~\eqref{eq:eta}.

\subsection{The hidden sign of $\Jp$}\label{sec:gauge}

That both signs gain the same energy is no coincidence but the consequence of a gauge symmetry, of the same kind as in any bipartite antiferromagnet. Let $\mathcal{U}$ reverse all spins of the odd layers, $\VEC{S}_i^{(l)}\to(-1)^l\VEC{S}_i^{(l)}$. All intralayer terms except the Zeeman term are invariant, while every interlayer bond changes sign. Hence
\begin{equation}\label{eq:gauge}
H(\Jp, B) = H\big(-\Jp,\, B_l=(-1)^l B\big)\circ\,\mathcal{U}.
\end{equation}
At $B=0$, every metastable state for $\Jp>0$, for instance a ferromagnetically stacked tube ($\eta_l=+1$), has a partner for $\Jp<0$ with antiferromagnetic stacking ($\eta_l=-1$) and the same energy, radius, minimum energy path and barrier (Appendix~\ref{app:gauge}). With interface-dependent couplings all $2^{N-1}$ sign combinations are equivalent. The mapping also holds for layer-dependent intralayer parameters, but it is broken by the Zeeman and dipolar interactions. The simulations confirm it: for $N=3$ all four sign combinations of $(J_\perp^{(12)},J_\perp^{(23)})$ give the same stability limits (Table~\ref{tab:signs}), and the relaxed tubes agree in energy to $10^{-14}\,|J_1|$ per spin (Sec.~\ref{sec:tubes}). All static zero-field results below therefore depend only on $|\Jp|$. The symmetry itself is simple, but its consequence for the skyrmion tubes is not: the sign of the interlayer coupling, which decides how the layers stack, becomes invisible at zero field. We return to it in Sec.~\ref{sec:field}, where a magnetic field brings it back.

\subsection{Ground-state phase diagram of the multilayer}\label{sec:limit}

\begin{figure*}[tp]
\includegraphics[width=\textwidth]{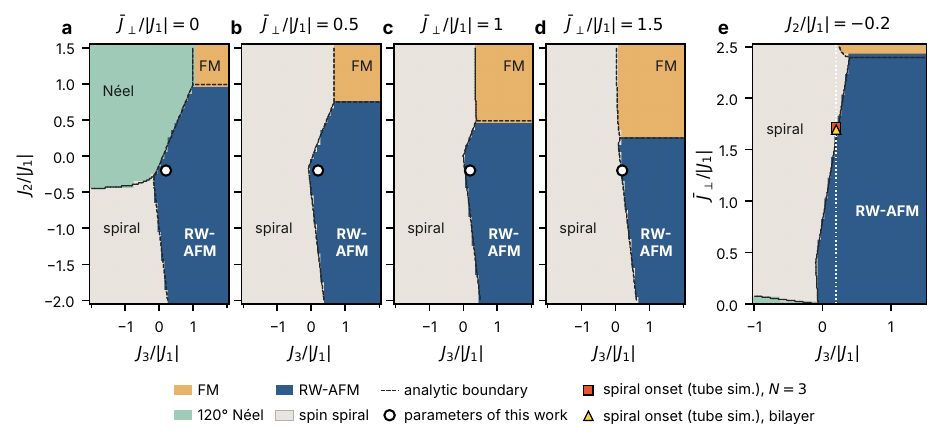}
\caption{\textbf{Ground-state phase diagram of the multilayer.} \textbf{a}--\textbf{d},~Heisenberg ground state ($D_3=K=0$) in the $J_2$--$J_3$ plane for an average interlayer coupling $\bar J_\perp/|J_1|=0$, $0.5$, $1$ and $1.5$, computed with \textsc{Spirit} for the monolayer (\textbf{a}) and for $N=3$ (\textbf{b}--\textbf{d}) on a grid with spacing $0.1\,|J_1|$ ($150\times150$ cells, eight starting states per point, lowest state shown). Dashed lines: phase boundaries of the single-$q$ model, Eq.~\eqref{eq:spiral}. The narrow layer-modulated states near phase boundaries discussed in the text are shown with the color of the adjacent single-$q$ phase; where \textsc{Spirit} ends in a different but exactly degenerate single-$q$ state on a phase boundary, the analytical phase is shown. The diagram is calculated for $J_\perp<0$; by Eq.~\eqref{eq:gauge} it is identical for $J_\perp>0$, with the stacking of adjacent layers reversed. The open circle marks the parameters of this work, $J_2/|J_1|=-0.2$, $J_3/|J_1|=0.2$; panel \textbf{a} reproduces Fig.~1A of Ref.~\cite{Aldarawsheh2023model}. \textbf{e},~Cut at $J_2/|J_1|=-0.2$ in the $J_3$--$\bar J_\perp$ plane, computed with \textsc{Spirit} for $N=3$ on a grid with spacing $0.05\,|J_1|$ ($D_3=K=0$); dashed lines: analytical boundaries. The dotted line marks $J_3/|J_1|=0.2$; symbols give the onset of spin spirals in the AFM skyrmion simulations, which include DMI and anisotropy, for three layers with equal couplings (square) and for the bilayer formed by layers 1 and 2 (triangle).}
\label{FIGgs}
\end{figure*}

We first ask how the interlayer coupling modifies the competition between the different Heisenberg ground states. For a single layer, the competition between the FM, the $120^\circ$ N\'eel and the RW-AFM state is already captured by the first- and second-neighbor exchange, $J_1$ and $J_2$~\cite{PKurz,Hardrat2009}; the third-neighbor exchange $J_3$ couples the spins within each of the four $J_3$ sublattices. In the multilayer, $\Jp$ enters as a new parameter. Figure~\ref{FIGgs}a shows the $J_2$--$J_3$ phase diagram of the monolayer ($\Jp=0$)~\cite{Aldarawsheh2023model}. It contains four regions: the FM, the $120^\circ$ N\'eel, the RW-AFM and the spin-spiral state. For AFM skyrmions the RW-AFM region is the relevant one. For sufficiently strong antiferromagnetic $J_2$ ($|J_2|>|J_1|/8$) the RW-AFM state is already the single-$q$ ground state at $J_3=0$ (for $J_2/|J_1|=-0.2$ even for slightly negative $J_3$). A ferromagnetic $J_3>0$, which couples the spins within each sublattice, enlarges the RW-AFM region and provides the ferromagnetic sublattices that host the AFM skyrmion.

To see how $\Jp$ affects the RW-AFM region we use two approaches. Analytically, for single-$\VEC{q}$ states with unit spins in all layers and optimal phase shifts between the layers, the energy per spin is (Appendix~\ref{app:spiral})
\begin{equation}\label{eq:spiral}
E(\VEC{q}) = -J_\parallel(\VEC{q}) - 2\bar J_\perp\,|\gamma(\VEC{q})|,\qquad
\bar J_\perp =\frac1N\sum_{l}|J_\perp^{(l,l+1)}| ,
\end{equation}
with the intralayer Fourier transform $J_\parallel(\VEC{q})=\sum_n J_n\sum_{j\in n}\cos(\VEC{q}\cdot\VEC{r}_{0j})$ and the triangle sum $\gamma(\VEC{q})=\sum_{j\in\triangle}e^{i\VEC{q}\cdot\VEC{r}_{0j}}$ over the three interlayer partners. Numerically, we computed the full diagrams with \textsc{Spirit} on a grid of $41\times36$ points with spacing $0.1\,|J_1|$. The monolayer and a film with $N=3$ were relaxed ($150\times150$ cells, $D_3=K=0$) from eight different starting states each, and the lowest result was kept (Appendix~\ref{app:gs}). For the monolayer, \textsc{Spirit} reproduces the analytical ground-state energy at all $1476$ points.

When the interlayer coupling is increased to $\bar J_\perp/|J_1|=0.5$, $1$ and $1.5$ [Fig.~\ref{FIGgs}b--d], the RW-AFM phase shrinks from $38\%$ to $27\%$ of the displayed parameter range, and its boundary to the spiral phase approaches the parameters used in this work (open circle). Equation~\eqref{eq:spiral} makes the origin transparent. Since the spins of a $120^\circ$ N\'eel triangle sum to zero, the N\'eel state gains no interlayer energy at all. Because $|\gamma|$ vanishes linearly at the K point, a spiral with $\VEC{q}$ slightly away from K always gains interlayer energy, so that for any $\bar J_\perp>0$ the N\'eel state turns into a spiral with $\VEC{q}$ close to K, i.e., a $120^\circ$ structure modulated on a long length scale; already at $\bar J_\perp=0.5\,|J_1|$ no N\'eel region remains [Fig.~\ref{FIGgs}b]. The FM state, which fully exploits the interlayer coupling ($|\gamma|=3$), grows. The RW-AFM state gains only $|\gamma|=1$ (Sec.~\ref{sec:gs}), so that a spiral with $\VEC{q}$ slightly off the M point, which gains more interlayer energy at the expense of intralayer exchange, eventually becomes favorable. For the films, wherever Eq.~\eqref{eq:spiral} predicts the RW-AFM state, \textsc{Spirit} finds no lower state, and the RW-AFM boundaries are confirmed within the grid resolution. With bilinear interactions alone, the RW-AFM state is degenerate with the multi-$Q$ states built from the three M points~\cite{PKurz,heinze,Beyer2025}; where \textsc{Spirit} ends in such a state, we count it as RW-AFM.

Figure~\ref{FIGgs}e zooms into the transition: at fixed $J_2/|J_1|=-0.2$ we vary $\bar J_\perp$ and $J_3$ instead ($2601$ points). At $J_3/|J_1|=0.2$ the RW-AFM state turns into a spiral between $\bar J_\perp/|J_1|=1.60$ and $1.65$, in agreement with the planar-spiral limit of Eq.~\eqref{eq:spiral}, $1.60\,|J_1|$ for $K=0$. The anisotropy of this work, $K/|J_1|=0.024$, favors the collinear RW-AFM state and shifts the limit to $1.73\,|J_1|$; for $N=3$ with equal couplings this corresponds to $|\Jp|\approx2.60\,|J_1|$, in agreement with the onset of spin spirals between $2.5$ and $2.6\,|J_1|$ in the skyrmion simulations (symbols in Fig.~\ref{FIGgs}e). Only directly below the FM phase ($\bar J_\perp\gtrsim2.35\,|J_1|$) is the RW-AFM state replaced by a layer-modulated state, in which the outer layers order differently from the inner ones.

Finally, we ask whether the diagram changes with the number of layers. We repeated the full scan for $N=2$, $4$ and $10$ at the same average couplings ($3\times1476$ points each, $72\times72$ cells; Appendix~\ref{app:gsN}). At the same average coupling per spin, $\bar J_\perp=|\Jp|(N-1)/N$, the phase diagram is independent of the thickness. The only exceptions are narrow strips along the boundary of the FM phase and along lines inside the spiral region, where layer-modulated states appear from $N=3$ on; the RW-AFM phase is not affected. The average coupling $\bar J_\perp$ is therefore the relevant parameter, and it will also control the stability of the skyrmion tubes (Sec.~\ref{sec:window}). Since interlayer couplings beyond $|J_1|$ are not expected in most materials, we focus on $|\Jp|\le|J_1|$ in the following, but map out the full range where needed.

\subsection{Structure and tilt of the AFM skyrmion tube}\label{sec:tubes}

\begin{figure*}[tp]
\includegraphics[width=\textwidth]{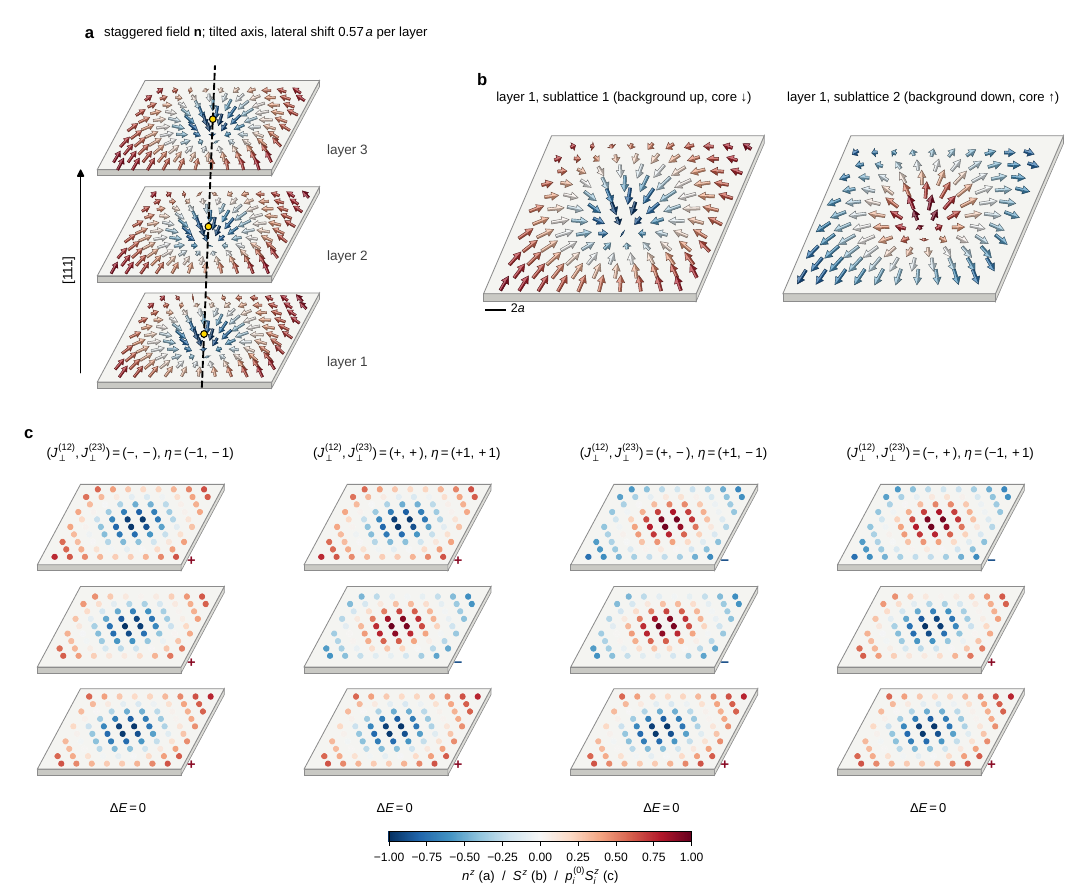}
\caption{\textbf{AFM skyrmion tube in a three-layer film} ($|J_\perp|=0.2\,|J_1|$). \textbf{a},~Oblique view for $J_\perp<0$: arrows show the staggered field $\VEC{n}_i=p_i\VEC{S}_i$ on one wound $J_3$ sublattice of each layer, colors $n^z$; yellow dots mark the texture centers, the dashed line the tilted tube axis. \textbf{b},~The two wound sublattices of layer~1 (A and C in Fig.~\ref{FIGsub}), each hosting a ferromagnetic N\'eel skyrmion of opposite polarity (colors $S^z$); the other two remain collinear (Fig.~\ref{FIGsub}). \textbf{c},~The four sign combinations of $(J_\perp^{(12)},J_\perp^{(23)})$, shown relative to one fixed lattice pattern, so that reversed layers appear with inverted colors; the energies agree to $10^{-14}\,|J_1|$ per spin, as required by Eq.~\eqref{eq:gauge}.}
\label{FIG2}
\end{figure*}

\begin{figure*}[tp]
\includegraphics[width=\textwidth]{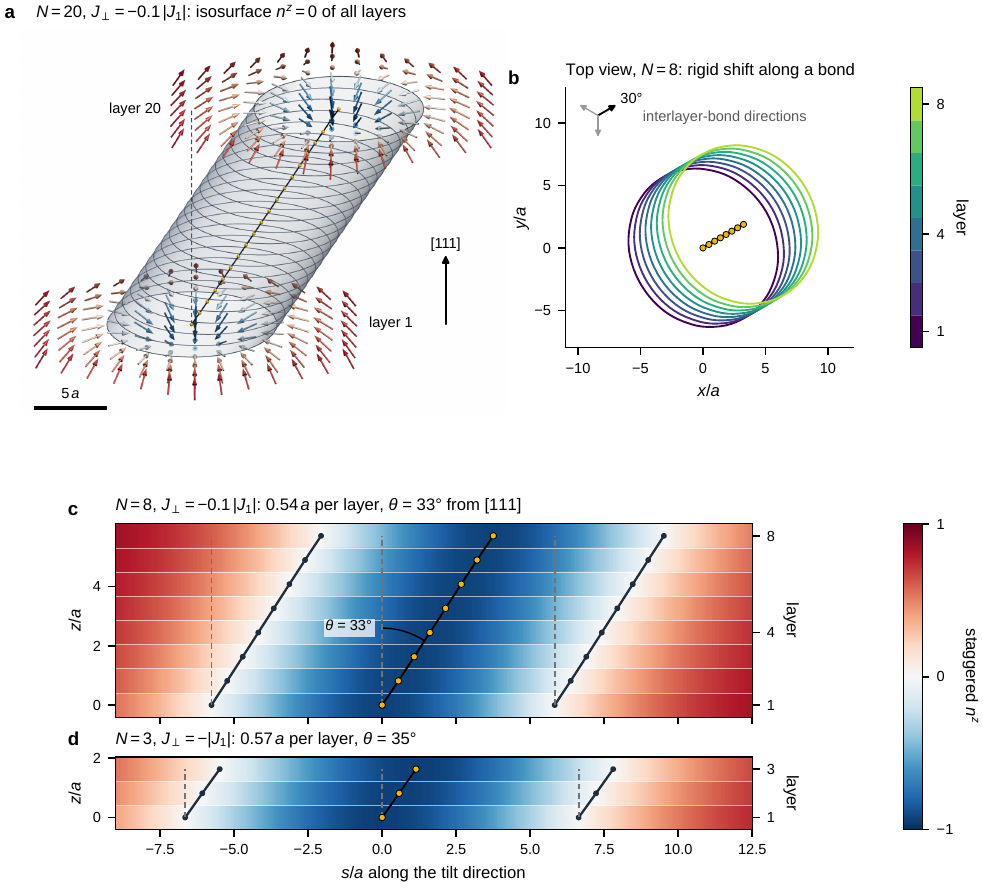}
\caption{\textbf{Tilt of the AFM skyrmion tube} (reference parameters). \textbf{a},~Tube in a film of $N=20$ layers ($\Jp=-0.1\,|J_1|$), in true proportions: isosurface $n^z=0$ of the staggered field (translucent), obtained by joining the core boundaries of all layers (thin lines); arrows: staggered field of layers~1 and~20 on one wound sublattice, colored by $n^z$; yellow dots: texture centers; dashed: a straight tube along $[111]$. \textbf{b},~Core boundaries of all layers seen from above. The tube shifts as a whole along the in-plane projection of one interlayer bond (arrows: in-plane projections of the bonds from a spin of layer $l$ to its partners in layer $l+1$, i.e., $-\boldsymbol{\delta}_j$ of Eq.~\eqref{eq:shift}; black: the majority bond along which the tube shifts; gray: the other majority bond, along which the mirror partner shifts, and the minority bond). \textbf{c},~\textbf{d},~$n^z$ in the vertical plane through the texture center of layer~1 along the tilt direction, one row per layer, for $N=8$, $\Jp=-0.1\,|J_1|$ (c) and $N=3$, $\Jp=-|J_1|$ (d); dots mark the core boundaries and the texture centers. The shift per layer is $0.54\,a$ and $0.57\,a$, i.e., the tube is inclined by $33^\circ$ and $35^\circ$ with respect to $[111]$ (fcc nearest-neighbor bond: $35.3^\circ$). In all panels $n^z$ is evaluated on the two wound sublattices and smoothed over $1\,a$.}
\label{FIGtilt}
\end{figure*}

Having established the conditions for the RW-AFM state, we now focus on the AFM skyrmions themselves. We use $|\Jp|=0.2\,|J_1|$ and the reference parameters of Sec.~\ref{sec:model}, which lie well inside the RW-AFM region of Fig.~\ref{FIGgs}. Each of the three layers then hosts an AFM skyrmion, and together they form a tube through the film [Fig.~\ref{FIG2}a], with the same radius $R=6.36\,a$ in every layer. In each layer, two of the four $J_3$ sublattices host ferromagnetic N\'eel skyrmions of opposite polarity, while the other two remain collinear [Fig.~\ref{FIG2}b]. For the tube, the registry parameter of Eq.~\eqref{eq:eta} is $\eta_l=\pm1.000$, following the signs of the respective couplings, and the four sign combinations of $(J_\perp^{(12)},J_\perp^{(23)})$ are mapped onto each other by the layer reversals of Eq.~\eqref{eq:gauge} [Fig.~\ref{FIG2}c]; their energies agree to $10^{-14}\,|J_1|$ per spin.

\begin{figure*}[tp]
\includegraphics[width=\textwidth]{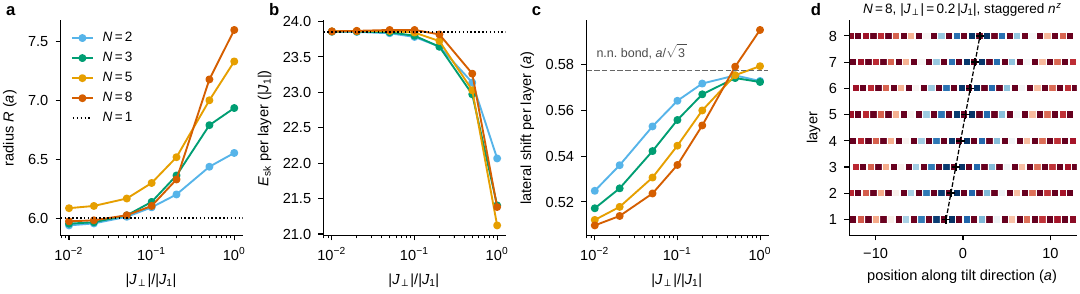}
\caption{\textbf{AFM skyrmion tubes vs.\ interlayer coupling and thickness.} \textbf{a},~Radius, \textbf{b},~skyrmion energy per layer and \textbf{c},~lateral shift of the texture center between adjacent layers vs.\ $|J_\perp|$ for $N=2,3,5,8$; dotted: monolayer, dashed in \textbf{c}: $a/\sqrt3$. \textbf{d},~Cut through the tube for $N=8$, $|J_\perp|=0.2\,|J_1|$ along the tilt direction (staggered $n^z$); crosses mark the texture centers, the dashed line the straight, tilted axis.}
\label{FIG3}
\end{figure*}

The most striking feature of the tube is its shape. The AFM skyrmions of adjacent layers are not stacked vertically but shifted laterally by close to $a/\sqrt3\approx0.58\,a$ [Figs.~\ref{FIGtilt} and \ref{FIG3}c], which is the length of the in-plane component of one interlayer nearest-neighbor bond. The tube therefore runs along an fcc nearest-neighbor ($\langle110\rangle$) direction rather than along the stacking direction. Figure~\ref{FIGtilt} visualizes this: the core boundaries of all layers join into a surface that is inclined with respect to $[111]$, while its cross section stays the same in every layer [Fig.~\ref{FIGtilt}b]. The tilt is intrinsic and not a memory of the initial state: a tube initialized strictly along the stacking direction relaxes into the same tilted state. Its origin becomes clear from the sublattices: the pair of sublattices hosting the skyrmion alternates from layer to layer, so that the tube follows a chain of interlayer nearest-neighbor bonds. The tilt persists for all thicknesses we studied [Fig.~\ref{FIG3}c,d], and how the shift depends on the coupling is discussed below. Its direction is pinned at $30^\circ$ from the RW rows; the mirror plane perpendicular to the rows maps the tube onto a partner tilted at $150^\circ$ (the mirror image of $30^\circ$) with the same energy (to $10^{-10}\,|J_1|$, verified for $N=3$ and $8$). Each tilted tube thus carries an additional Ising-like degree of freedom.

A simple argument shows why the frustrated coupling favors such a displacement. For a texture that varies slowly on the scale of the lattice, the exchange field that a spin at in-plane position $\VEC{r}$ of layer $l+1$ receives from its three partners can be expanded in the staggered field $\VEC{n}$ of layer $l$. With the in-plane vectors $\boldsymbol{\delta}_j$ from the spin to its partners and the signs $p_j=(+,+,-)$ of the RW-AFM pattern on the triangle, where $j=3$ labels the minority partner,
\begin{equation}\label{eq:shift}
\sum_{j} p_j\,\VEC{n}^{(l)}(\VEC{r}+\boldsymbol{\delta}_j)\simeq\VEC{n}^{(l)}(\VEC{r})+\Big(\sum_j p_j\boldsymbol{\delta}_j\Big)\cdot\nabla\VEC{n}^{(l)}\simeq\VEC{n}^{(l)}(\VEC{r}-2\boldsymbol{\delta}_3),
\end{equation}
since $\sum_j\boldsymbol{\delta}_j=0$. Because the three signs do not cancel, the frustrated triangle does not probe the texture of the layer below at the position of the spin but at a point displaced by $-2\boldsymbol{\delta}_3$, of length $2a/\sqrt3$. The interlayer energy is therefore lowest when the texture of layer $l+1$ is displaced by $2\boldsymbol{\delta}_3$ with respect to that of layer $l$; a straight tube is not the natural reference of the frustrated stack. For a texture in which all four sublattices wind, Eq.~\eqref{eq:shift} predicts a shift of exactly $2a/\sqrt3\approx1.15\,a$ per layer, perpendicular to the RW rows, which is what we find for the concentric tube of Sec.~\ref{sec:chain}. In a single tube only two of the four sublattices wind, and the wound pair alternates from layer to layer. A wound spin of layer $l+1$ then has exactly one wound partner in layer $l$, along a majority bond, say $j=1$; its two other partners, one majority and one minority, belong to the collinear sublattices and are antiparallel to each other, so that their contributions cancel exactly. The sum in Eq.~\eqref{eq:shift} reduces to the single term $\VEC{n}^{(l)}(\VEC{r}+\boldsymbol{\delta}_1)$, and the texture of layer $l+1$ is displaced by $-\boldsymbol{\delta}_1$, i.e., by $a/\sqrt3$ along the in-plane projection of the majority bond that points from layer $l$ to layer $l+1$ [black arrow in Fig.~\ref{FIGtilt}b]; the other majority bond, $-\boldsymbol{\delta}_2$, gives the mirror partner. Both cases follow the same rule: the texture of layer $l+1$ is displaced by $-\sum_j' p_j\boldsymbol{\delta}_j$, where the sum runs over the wound partners only. For the single tube this result does not rely on the gradient expansion, which is why the shift approaches $a/\sqrt3$ for strong coupling [Fig.~\ref{FIG3}c].

Next, we consider AFM skyrmion tubes as a function of the interlayer coupling and of the film thickness. Figure~\ref{FIG3} shows single AFM skyrmion tubes for $N=1,2,3,5,8$ layers and $|\Jp|/|J_1|=0.01$--$1$. For weak coupling, $|\Jp|\lesssim0.05\,|J_1|$, radius and energy per layer coincide with the monolayer ($R=6.0\,a$, $E_\mathrm{sk}\approx23.9\,|J_1|$). Stronger coupling enlarges the skyrmion [Fig.~\ref{FIG3}a], to $R=6.6\,a$ ($N=2$) and $7.6\,a$ ($N=8$) at $|\Jp|=|J_1|$, and lowers its energy per layer by 7--12\% [Fig.~\ref{FIG3}b], because the frustrated coupling softens the RW-AFM background (Sec.~\ref{sec:limit}). The lateral shift per layer [Fig.~\ref{FIG3}c] increases from $0.51$--$0.53\,a$ towards $a/\sqrt3\approx0.577\,a$ for $|\Jp|\gtrsim0.5\,|J_1|$ and accumulates over the film: for the ideal fcc interlayer distance $a\sqrt{2/3}$ the tube is inclined by $\arctan(1/\sqrt2)\approx35^\circ$, and for $N=8$ the core in the top layer is displaced by $3.9\,a$ with respect to the bottom layer [Fig.~\ref{FIG3}d]. For $D_3/|J_1|=0.04$, where the tubes are three times larger, the shift per layer is essentially unchanged ($0.54$--$0.58\,a$). The tilt is thus a property of the stacking geometry, not of the size of the skyrmion.

\subsection{Why only tubes: layer-confined textures}\label{sec:confined}

So far we have considered tubes that extend through the whole film. We now ask whether an AFM skyrmion can also exist in only part of the film, analogous to chiral bobbers in ferromagnets~\cite{Rybakov2015,Zheng2018}. To this end, we placed a relaxed monolayer AFM skyrmion into the bottom layer of a trilayer whose other two layers are in the uniform RW-AFM state. We find that it survives only for extremely weak coupling, $|\Jp|\le5\times10^{-4}\,|J_1|$, and collapses already for $|\Jp|\ge10^{-3}\,|J_1|$. Even doubling the DMI raises this limit only to $0.03$--$0.05\,|J_1|$.

The reason is the registry of Sec.~\ref{sec:gs}: the uniform neighboring layer exerts a staggered exchange field of magnitude $2|\Jp|$, which couples directly to the N\'eel order. AFM skyrmions, robust against uniform fields, are extremely sensitive to such a field. A tube through all layers, in contrast, never breaks: in a six-layer film of two strongly coupled blocks joined by a weak interface $J_w$, it remains intact down to $J_w=0$ and only acquires a kink at the weak interface, whereas a skyrmion confined to one block requires $|J_w|\lesssim3\times10^{-3}\,|J_1|$.

This has a practical consequence for films in which the DMI originates from an interface. Redistributing the DMI among the layers of a relaxed trilayer tube (Table~\ref{tab:dmi}) shows that, to a good approximation, the total DMI decides whether the tube survives, with a critical average per layer of $\bar D_3^c\approx0.027$--$0.030\,|J_1|$, close to the monolayer threshold. With the DMI concentrated at the interface, the tube becomes conical for weak and remains nearly cylindrical for strong coupling. If the anisotropy is redistributed instead, the tube survives every distribution with the same total and stays cylindrical, with layer radii that differ by less than $0.2\,a$ (Table~\ref{tab:K}). Only for weak coupling and a thick film ($N=5$, $|\Jp|=0.2\,|J_1|$, all DMI in the bottom layer) does a small skyrmion remain confined to the interface layer ($R=2.6\,a$), whereas for $|\Jp|=|J_1|$ the tube survives as a cone (Appendix~\ref{app:layers}). In coupled films, AFM skyrmions thus exist as tubes through the whole film, governed by the thickness-averaged DMI and anisotropy.

\subsection{Stability window of the tube}\label{sec:window}

\begin{figure}[tbp]
\includegraphics[width=\columnwidth]{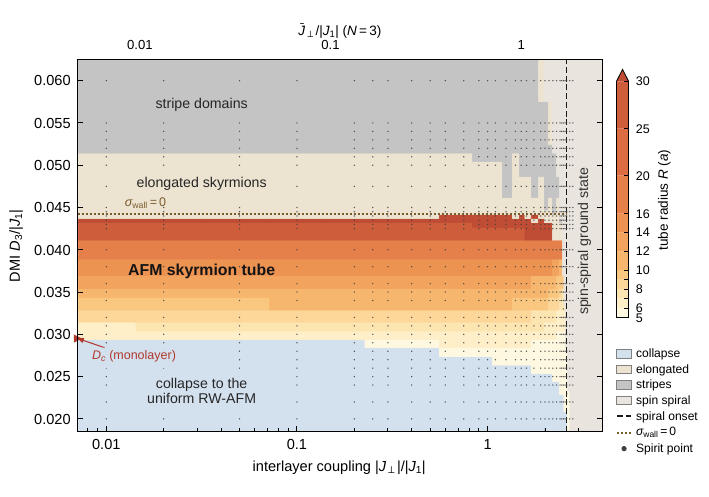}
\caption{\textbf{Phase diagram of AFM skyrmion tubes.} Final state after relaxing an initially straight single tube in a three-layer film vs.\ $|J_\perp|$ and $D_3$ ($K/|J_1|=0.024$; $932$ \textsc{Spirit} relaxations with $250\times250$ cells, each filling the cell bounded by the midpoints to its neighbors). In the tube region the color gives the radius. Dotted: zero line energy of the softest domain wall, above which elongated skyrmions and stripe domains are stages of the same unconverged elongation. Red arrow: collapse threshold of the monolayer. Dashed: analytical spiral instability without DMI, Eq.~\eqref{eq:spiral}. Top axis: average coupling $\bar J_\perp=2|J_\perp|/3$. Continued relaxations at $|J_\perp|=1.4$--$1.5\,|J_1|$, not included here, extend the tube region to $D_3/|J_1|=0.045$ (Appendix~\ref{app:phasedetail}).}
\label{FIGphase}
\end{figure}

\begin{figure*}[tp]
\includegraphics[width=\textwidth]{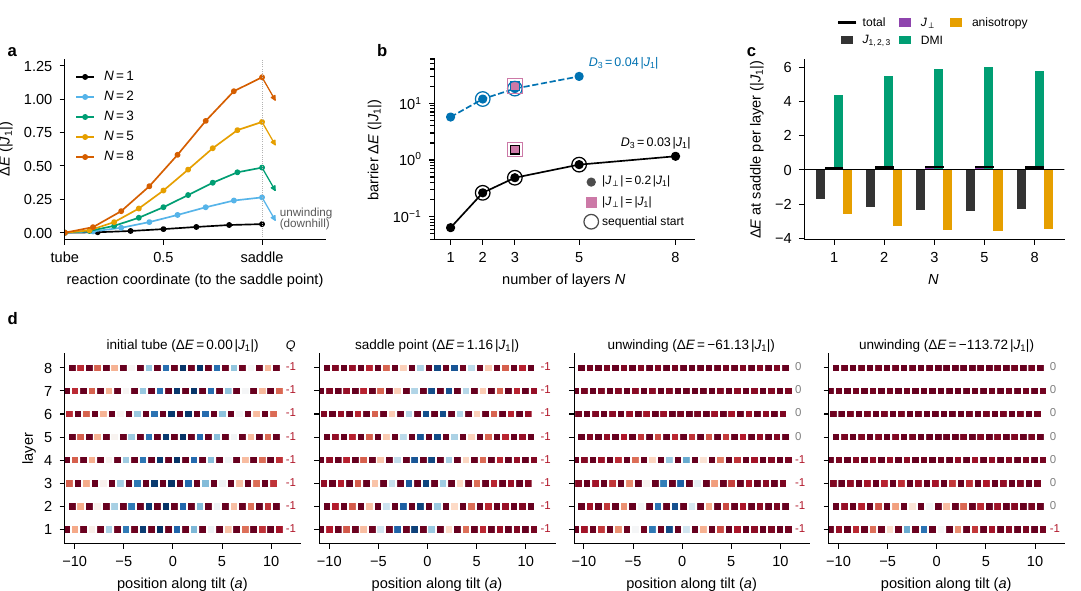}
\caption{\textbf{Collapse of AFM skyrmion tubes.} \textbf{a},~Minimum energy paths for $N=1,2,3,5,8$ ($|J_\perp|=0.2\,|J_1|$). \textbf{b},~Barrier vs.\ $N$ for $D_3/|J_1|=0.03$ (black) and $0.04$ (blue), $|J_\perp|=0.2\,|J_1|$ (circles) and $|J_1|$ (squares, $N=3$); filled: simultaneous, open: sequential initial path. \textbf{c},~Energy change per layer at the saddle point by interaction. \textbf{d},~Cuts through the eight-layer tube along the tilt direction for the initial state, the saddle point and two later images; numbers give the charge per wound sublattice.}
\label{FIG5}
\end{figure*}

In the previous sections we used fixed parameters that give AFM skyrmion tubes. We now ask which parameters are needed to obtain them in general. To this end we computed a phase diagram of the DMI versus the interlayer coupling for a film with $N=3$ layers (Fig.~\ref{FIGphase}). It shows a window in which AFM skyrmion tubes of different sizes exist. For weak coupling, $|\Jp|\le0.2\,|J_1|$, this window is the same as for the monolayer skyrmion, $0.030\le D_3/|J_1|\le0.0437$, and the radius grows from $6\,a$ to $33\,a$ across it. Outside the window the tube decays into different states: below it, it collapses into the uniform RW-AFM state; above it, it turns into elongated skyrmions and stripe domains; and for strong coupling the background itself becomes a spin spiral. With increasing $|\Jp|$ the lower boundary moves down, in nearly equidistant steps in $\log|\Jp|$, to $D_3/|J_1|=0.026$ at $|\Jp|\approx2\,|J_1|$ and $0.020$ at $2.6\,|J_1|$, so that the window widens by up to about $30\%$ before it closes near the spiral instability.  The upper boundary, in contrast, stays fixed. Only close to the spiral instability of Sec.~\ref{sec:limit} does the window also close from above, because the DMI supports the spiral.

The reason why the upper boundary does not move lies in the structure of the tube. Inside the tube two of the four $J_3$ sublattices are reversed, so the interior is simply a second rotational domain of the RW-AFM state, degenerate with the background. A large tube then costs nothing but the domain wall around it, $E\approx2\pi RN\sigma$, where $\sigma$ is the line energy of the wall per layer. At zero field, $\sigma$ decreases linearly with the DMI and vanishes at $D_3/|J_1|=0.0442$ for the softest wall orientation. It does so for every coupling up to $|\Jp|=2.3\,|J_1|$, because this wall is identical in all layers and costs no interlayer energy (Appendix~\ref{app:wall}). This is where the window ends, at $D_3/|J_1|=0.0437$--$0.0442$ for $|\Jp|\lesssim1.9\,|J_1|$; only at $|\Jp|=1.4$--$1.5\,|J_1|$ do very large round tubes persist up to $0.045$ after continued relaxation, which Fig.~\ref{FIGphase} does not include (Appendix~\ref{app:phasedetail}). Beyond this point every additional piece of wall lowers the energy, and an elongating tube keeps growing, as in the strip-out instability of isolated skyrmions~\cite{Bogdanov1994}. Elongated skyrmions and stripe domains are then not distinct phases but snapshots of one and the same, very slow process, which we followed far beyond the standard iteration limit (Appendix~\ref{app:phasedetail}). We will meet this wall energy again in a magnetic field, where it decides how far the tube expands (Sec.~\ref{sec:field}).

This raises the question of whether the window changes with the number of layers. We therefore repeated the diagram for $N=2$ and $N=10$. At the same average coupling $\bar J_\perp=|\Jp|(N-1)/N$ the window agrees with that of $N=3$ within one grid step up to $\bar J_\perp\approx|J_1|$. At stronger coupling the lower boundary still agrees within one step for $N=10$, whereas for the bilayer it lies up to two steps ($0.002\,|J_1|$) higher (Appendix~\ref{app:phaseN}).  The stabilization of small tubes is thus a function of $\bar J_\perp$, not a property of the middle layer of the trilayer. When the anisotropy is varied as well, the tube exists in a band of the $D_3$--$K$ plane bounded by $\kappa=D_3/\sqrt{K|J_1|}\approx0.19$ and $0.28$--$0.29$, as for the monolayer, and all radii collapse onto a single curve $R\sqrt{K/|J_1|}$ vs.\ $\kappa$ (Appendix~\ref{app:DK}). Strong coupling keeps this scaling and only shifts the lower boundary, by $1.5$--$3.7\times10^{-3}\,|J_1|$ for all $N$. The reference parameters ($\kappa=0.194$) lie just above this boundary, which explains the small collapse barriers discussed next.

\subsection{Thermal stability of AFM skyrmion tubes}\label{sec:gneb}

\begin{figure*}[tp]
\includegraphics[width=\textwidth]{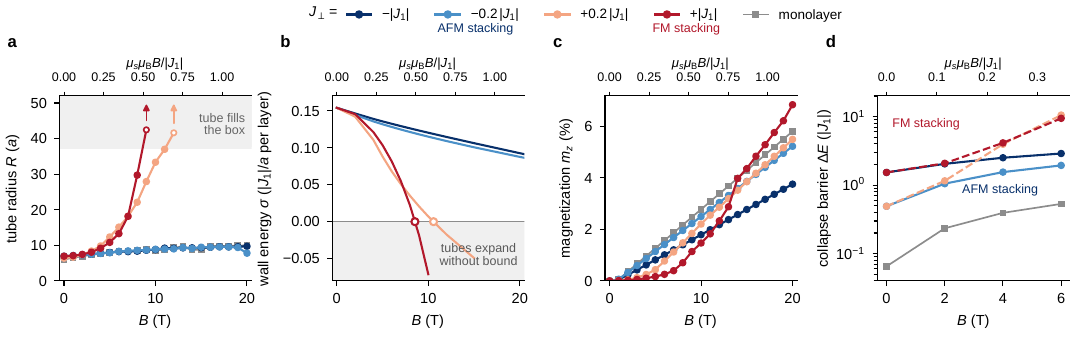}
\caption{\textbf{Field response of FM- and AFM-stacked tubes} ($N=3$, $D_3/|J_1|=0.03$, $150\times150$ cells). Above about $1$~T the two $J_3$ sublattices of the background that are antiparallel to the field cant weakly; the background never flops in this field range (Sec.~\ref{sec:field}). Blue: antiferromagnetic, red: ferromagnetic stacking, gray: monolayer. \textbf{a},~Radius vs.\ field; open symbols: the tube fills the box, arrows: unbounded expansion. \textbf{b},~Line energy $\sigma$ per layer of the softest straight wall between the inner and outer domain; open circles: $\sigma=0$. \textbf{c},~Magnetization per spin. \textbf{d},~Collapse barrier (GNEB); solid: antiferromagnetic, dashed: ferromagnetic stacking. Top axes: $\mu_s\mu_\mathrm{B}B/|J_1|$.}
\label{FIG4}
\end{figure*}

We now turn to the stability of the AFM skyrmion tube against thermal fluctuations. To this end, we compute the energy barrier for its collapse with GNEB (Sec.~\ref{sec:sim}) for tubes with $N=1,2,3,5,8$ layers ($|\Jp|=0.2\,|J_1|$) and for $N=3$ with $|\Jp|=|J_1|$, each starting from two different initial paths, a simultaneous collapse of all layers and a layer-by-layer collapse. Both converge to the same minimum energy path, shown in Fig.~\ref{FIG5}a. Up to the saddle point the tube shrinks uniformly in all layers, retaining its topological charge, to about $25$ reversed spins per layer. The charge is removed only after the saddle point [Fig.~\ref{FIG5}d]. The barrier is therefore set by the collective shrinking of the whole tube and increases with $N$ [Fig.~\ref{FIG5}b], from $0.064\,|J_1|$ ($N=1$) to $0.26$, $0.49$, $0.83$ and $1.16\,|J_1|$ ($N=2,3,5,8$), and with the coupling, to $1.53\,|J_1|$ for $N=3$ at $|\Jp|=|J_1|$. At the saddle point the loss of DMI energy is nearly compensated by the gain in exchange and anisotropy energy [Fig.~\ref{FIG5}c], as in the monolayer~\cite{Aldarawsheh2023model}.

These barriers are small because the reference DMI lies close to the lower boundary of the window. For $D_3/|J_1|=0.04$ they are one to two orders of magnitude larger, $5.7$--$29.7\,|J_1|$ for $N=1$--$5$, and grow linearly with $N$; the saddle point of $N=5$ is then already conical. For thicker films we therefore expect a crossover to a surface-nucleated collapse with a barrier that saturates with $N$. By Eq.~\eqref{eq:gauge}, the barriers are identical for both stackings at zero field. The attempt frequencies~\cite{Bessarab2019,Potkina2020} can differ, because their dynamical factor depends on the precession of the spins, which the mapping does not preserve (Appendix~\ref{app:gauge}).

\subsection{Field response: breaking the equivalence of the stackings}\label{sec:field}

\begin{figure*}[tp]
\includegraphics[width=\textwidth]{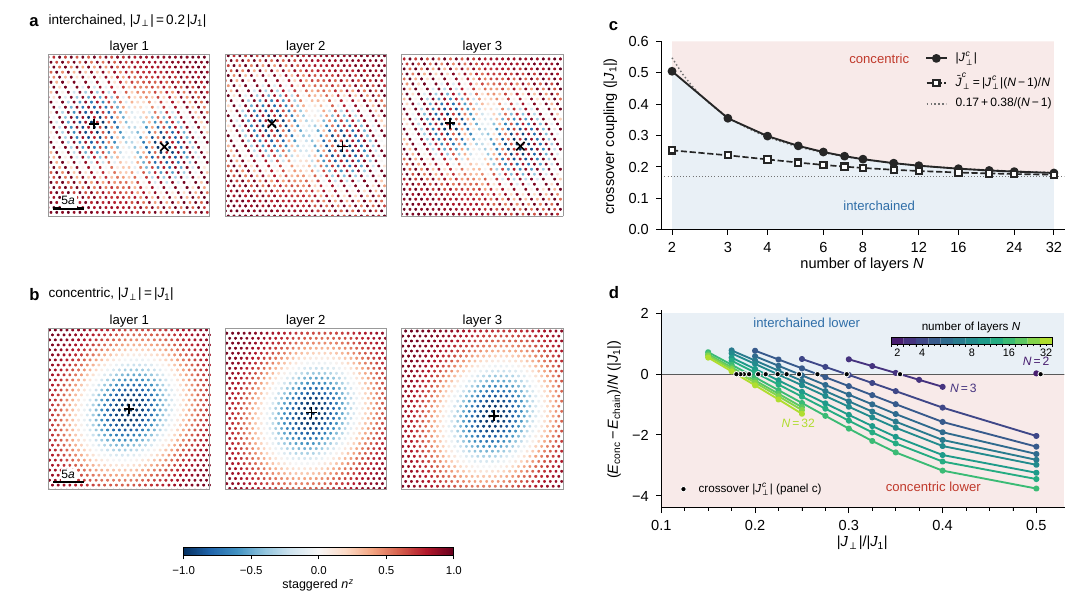}
\caption{\textbf{Two AFM skyrmions per layer.} \textbf{a},~Interchained tube ($N=3$, $|J_\perp|=0.2\,|J_1|$) and \textbf{b},~concentric tube ($N=3$, $|J_\perp|=|J_1|$): staggered $n^z$ of each layer; $+$ and $\times$ mark the cores of the two complementary sublattice pairs. \textbf{c},~Crossover coupling $|J_\perp^c|$ (filled) and $\bar J_\perp^c=|J_\perp^c|(N-1)/N$ (open) vs.\ $N$; dotted: Eq.~\eqref{eq:crossover} with $J_\infty=0.17\,|J_1|$ and $C=0.38\,|J_1|$. \textbf{d},~Energy difference per layer between the concentric and the interchained tube vs.\ $|J_\perp|$ for $N=2$--$32$; missing points: in this scan the interchained starting state relaxed into the concentric tube ($N=3$ at $|J_\perp|=0.5\,|J_1|$); with a different start it is metastable up to $1.5\,|J_1|$ (Sec.~\ref{sec:chain}). Small black dots: zero crossings, i.e., the points of \textbf{c}.}
\label{FIGchain}
\end{figure*}

A magnetic field is the only interaction in the model that distinguishes ferromagnetically ($\Jp>0$) and antiferromagnetically ($\Jp<0$) stacked tubes: at zero field both have the same energy landscape [Eq.~\eqref{eq:gauge}, Fig.~\ref{FIG2}c]. We apply the field along $\hat{\VEC{z}}$, the same in all layers, with $0$--$20$~T, to the relaxed tubes of a trilayer with $\Jp/|J_1|=\pm0.2$ and $\pm1$.

Before turning to the tubes, it is worth asking how the background itself responds. In an easy-axis antiferromagnet a field along the axis eventually flops the collinear order into a canted state with the staggered order in the plane. The induced magnetization is parallel in all layers and therefore couples to the full triangle of interlayer partners, $|\gamma(0)|=3$, whereas the staggered order feels only $|\gamma(\mathrm{M})|=1$. Converting staggered order into uniform magnetization thus costs, per spin,
\begin{equation}\label{eq:c}
c=J_\parallel(\mathrm{M})-J_\parallel(0)-K+\frac{2(N-1)}{N}\big(|\Jp|-3\Jp\big),
\end{equation}
and comparing the flopped state, $E_\mathrm{RW}-h^2/4c$ with $h=\mu_s\mu_\mathrm{B}B$, with the collinear one, $E_\mathrm{RW}-K$, gives the field $h_\mathrm{sf}=2\sqrt{cK}$ at which the two cross: $16.6$~T for the monolayer ($c=9.58\,|J_1|$), $16.1$ and $14.0$~T for $\Jp/|J_1|=0.2$ and $1$, and $17.4$ and $20.3$~T for $\Jp/|J_1|=-0.2$ and $-1$ ($N=3$), as we confirmed by relaxing uniform states. The RW-AFM background, however, never flops. Because its exchange energy is degenerate for the three M points, the two $J_3$ sublattices antiparallel to the field can cant in the plane, in opposite directions, at the cost of the anisotropy alone, while the two parallel sublattices remain collinear. This partial canting sets in at $h=2K$, i.e., $0.83$~T, for the monolayer and for antiferromagnetic stacking, and at $2.0$--$2.4$~T for ferromagnetic stacking; the magnetization then grows with the slope $\mu_s\mu_\mathrm{B}/2c$, and the partially canted state lies about $0.02\,|J_1|$ per spin below the flopped one throughout $13$--$20$~T (for $\Jp=|J_1|$ the two merge only near $20$--$25$~T). The background of our simulations is in this state: far from the tube the antiparallel sublattices cant to $S^z\approx-0.91$ to $-0.94$ at $15$~T, and the magnetization grows by $0.30$, $0.27$ and $0.20\,\%$/T for the monolayer and $\Jp/|J_1|=-0.2$ and $-1$, in agreement with $\mu_s\mu_\mathrm{B}/2c=0.30$, $0.27$ and $0.19\,\%$/T. The tubes of Fig.~\ref{FIG4} are thus embedded in a weakly canted, but never flopped, background over the whole field range.

In this background, the two stackings behave in strikingly different ways. With ferromagnetic stacking the radius of the tube grows strongly with the field [Fig.~\ref{FIG4}a]: for $\Jp=|J_1|$ it reaches $18\,a$ at $7$~T and $30\,a$ at $8$~T, and at $9$~T the tube fills the box; for $\Jp=0.2\,|J_1|$ the box is filled at $12$~T. With antiferromagnetic stacking the radius hardly changes, and the tube behaves like the monolayer skyrmion; only its cross section becomes elliptical along the softest wall direction. The explanation is again the domain wall of Sec.~\ref{sec:window}. Since the inner domain remains degenerate with the background in a field, a tube expands without bound once $\sigma<0$. In the wall the rotating sublattices pass through the plane and can cant towards the field, so that $\sigma$ decreases with $B$ [Fig.~\ref{FIG4}b], and it decreases fastest where canting is cheapest, i.e., for ferromagnetic stacking. For the softest orientation $\sigma$ vanishes at $8.5$ and $10.6$~T for $\Jp=|J_1|$ and $0.2\,|J_1|$, consistent with the expansion, and independently of the thickness ($8.4$~T for $N=5$). For antiferromagnetic stacking and for the monolayer, in contrast, $\sigma$ remains positive far beyond the field range of Fig.~\ref{FIG4} and vanishes only at $51$--$56$~T, so that these tubes do not expand. A single ferromagnetically coupled interface is enough to bring the threshold down to $9$--$15$~T (Appendix~\ref{app:checks}).

The same contrast shows up in the thermal stability. At $B=0$ the GNEB barriers for both signs agree exactly, as required by Eq.~\eqref{eq:gauge} [Fig.~\ref{FIG4}d]. At $6$~T the barrier rises for antiferromagnetic stacking to $1.94$ and $2.89\,|J_1|$ for $|\Jp|=0.2\,|J_1|$ and $|J_1|$ (factors of $4.0$ and $1.9$), but much more steeply for ferromagnetic stacking, to $10.5$ and $9.4\,|J_1|$ (factors of $21$ and $6.1$), because the saddle point is always a small shrunk tube and the barrier grows with the size of the tube that has to shrink. All fields scale with $|J_1|/\mu_s$. For $|J_1|\approx10$~meV and $\mu_s\approx3$--$4\,\mu_\mathrm{B}$, typical of Mn and Cr, the expansion threshold of ferromagnetically stacked tubes translates into about $20$--$35$~T and may thus remain within reach of high-field facilities. The field dependence of the tube size and stability thus reveals the sign of the interlayer coupling, which is hidden at zero field.

\subsection{Two AFM skyrmions per layer: interchained and concentric tubes}\label{sec:chain}

Having discussed single AFM skyrmion tubes, we now turn to two AFM skyrmions per layer. In the monolayer, two AFM skyrmions on complementary sublattice pairs overlap into an interchained AFM skyrmion~\cite{Aldarawsheh:963986}. In the multilayer this state continues as a pair of interchained tubes [Fig.~\ref{FIGchain}a]. In addition, we find a further spin texture that does not occur in the monolayer: the concentric tube, in which all four sublattices wind around the same center [Fig.~\ref{FIGchain}b]. In the monolayer, a concentric start relaxes into the interchained pair, so that the concentric tube exists only in the multilayer. We relaxed both, together with the single tube, for $N=1$--$32$ and $|\Jp|/|J_1|=0.05$--$1.5$, and classified each final state independently of its start. In all two-skyrmion states every $J_3$ sublattice carries $|Q|=1$. The binding energy $E_\mathrm{bind}=E_2-2E_1$ is measured relative to two single tubes.

Which of the two states is preferred depends on the coupling. For weak coupling the interchained tube is the only two-skyrmion state. Different starting distances relax into the same structure with a core distance of about $12$--$13\,a$$\,\approx2R$.  The two tubes attract each other, with $E_\mathrm{bind}=-3.86\,|J_1|$ in the monolayer and about $-2.7\,|J_1|$ per layer in thicker films. The weaker binding reflects a competition with the tilt: interchaining reduces the tilt of each tube to $0.23$--$0.25\,a$ per layer, less than half of the value of an isolated tube. Strong coupling, which favors the tilt, changes the picture. For $N=3$ the concentric tube becomes lower in energy than the interchained one above $|\Jp^c|\approx0.35\,|J_1|$ [Fig.~\ref{FIGchain}c,d], by $1.4$--$2.0\,|J_1|$ per layer at $|\Jp|=0.5$--$1\,|J_1|$ (separate relaxations from both initial states, in which the interchained tube remains metastable up to $|\Jp|=1.5\,|J_1|$).  It is round and tilted by $1.13$--$1.14\,a$ per layer, about twice as strongly as a single tube, whereas the interchained tube stretches to core distances of $14$--$16\,a$. The tilt of the concentric tube also has a different origin. In a single tube only two sublattices are wound, and the alternation of this pair from layer to layer guides the tube along one interlayer bond, at $30^\circ$ from the RW rows (Sec.~\ref{sec:tubes}). In the concentric tube all four sublattices are wound in every layer ($|Q|=1$ each), so that no pair can alternate. Instead, the tube tilts within the mirror plane, i.e., perpendicular to the rows and halfway between the two degenerate directions of a single tube. Per layer it moves opposite to the in-plane component of the third interlayer bond, by close to twice its length, $2a/\sqrt3\approx1.15\,a$, exactly as Eq.~\eqref{eq:shift} predicts for a texture in which all sublattices wind. The mirror maps the concentric tube onto itself (identical energy and tilt), so that, unlike a single tube, it carries no Ising-like degree of freedom.

The crossover occurs for all thicknesses and moves to weaker coupling with $N$ [Fig.~\ref{FIGchain}c]. This follows from a simple energy balance: if the concentric arrangement costs $\varepsilon$ per layer and an additional $\varepsilon_s$ per surface layer, and gains $g|\Jp|$ per interface by following the tilt, the energy difference vanishes at
\begin{equation}
|\Jp^c|=J_\infty+\frac{C}{N-1},\qquad J_\infty=\frac{\varepsilon}{g},\quad C=J_\infty+\frac{2\varepsilon_s}{g}.
\label{eq:crossover}
\end{equation}
A fit to $N\ge3$ gives $J_\infty=0.17\,|J_1|$ and $C=0.38\,|J_1|$ with deviations below $0.004\,|J_1|$; fitted to $N\le16$ only, it predicts the crossover for $N=20$--$32$ within $0.003\,|J_1|$, whereas a bulk term alone deviates by up to $0.04\,|J_1|$. The surface layers thus add a cost, and the crossover saturates at $|\Jp^c|\approx0.17\,|J_1|$ in thick films. Slightly below the crossover the concentric tube is a local minimum for some thicknesses and a saddle point for others (Table~\ref{tab:perturb}). Above the crossover, in contrast, both states are metastable over a wide range: for $N=3$ the interchained tube survives up to $|\Jp|=1.5\,|J_1|$, while the concentric tube is a local minimum already at $|J_1|$. Which of them forms is then a matter of history rather than of energy.

Both two-skyrmion states are considerably more stable than a single tube (Appendix~\ref{app:chaingneb}). Losing one tube of an interchained pair costs $0.69$, $2.18$ and $3.20\,|J_1|$ for $N=1$, $3$ and $5$, four to eleven times the collapse barrier of a single tube. The concentric tube cannot lose a single tube, because the bonds between its sublattices lock their radii; it collapses as a whole, with barriers of $2.2$--$16.1\,|J_1|$ for $N=3$ and $5$ at $|\Jp|=0.5$--$1\,|J_1|$, four times the single-tube barrier at $|\Jp|=|J_1|$.

\section{Conclusions}\label{sec:concl}

We extended the minimal spin model for intrinsic AFM skyrmions on triangular lattices to fcc-stacked RW-AFM multilayers. One ingredient turned out to control almost everything: the geometric frustration of the interlayer exchange. Because each spin couples to a triangle of the adjacent layer, $J_\perp$ only selects the registry of neighboring layers, gains the same energy for both signs, and destabilizes the RW-AFM order above an average coupling of about $1.7\,|J_1|$.

The frustration leaves three marks on the AFM skyrmion. The first is geometric. The skyrmion becomes a tube through the whole film, and this tube is tilted by about $35^\circ$, because the frustrated triangle probes the layer below at a laterally displaced point, with two degenerate tilt directions. Textures confined to part of the film, in contrast, are destroyed by the staggered exchange field of their neighbors, unless the layers are practically decoupled or, in a thick film, the DMI resides in a single layer and the coupling is weak. The tube is stable in a DMI window that widens with the average coupling and ends where the line energy of its domain wall vanishes, and it collapses by shrinking uniformly, with a barrier that grows with thickness and coupling. The second mark is a hidden sign. Ferromagnetically and antiferromagnetically stacked tubes cannot be distinguished at zero field, but a magnetic field along the easy axis separates them through the energy of the domain wall: ferromagnetically stacked tubes expand at $8$--$12$~T and are several times more stable against collapse before they do, whereas antiferromagnetically stacked tubes stay compact; their wall keeps a positive line energy up to about $50$~T, while the background merely cants. The third mark appears with two AFM skyrmions per layer, where the film hosts interchained tubes at weak and concentric tubes at strong coupling, with a crossover coupling $|J_\perp^c|\approx[0.17+0.38/(N-1)]\,|J_1|$ whose thickness dependence separates a bulk from a surface contribution.

The RW-AFM order underlying the model has been observed in Mn monolayers that grow in fcc stacking on Re(0001)~\cite{Paper_Mn_RE_0001,Spethmann2021} and is predicted for Cr on PdFe/Ir(111)~\cite{Aldarawsheh:963986,Aldarawsheh2023model} and for Mn on Ag(111) at sufficiently strong magnetic disorder~\cite{Soezeri2024MnAg}. For a Mn bilayer on Ir(111), first-principles calculations find a triple-$Q$ state, i.e., a superposition of three RW-AFM states, in each layer with an antiferromagnetic interlayer exchange~\cite{Beyer2025}; that bilayer is, however, hcp stacked and stabilized by interlayer higher-order exchange, the two most important extensions of the present model. In the bulk limit, the antiferromagnetically stacked RW-AFM state is the type-I order of the fcc lattice viewed along $[111]$, so that $[111]$ films of fcc type-I antiferromagnets on substrates with strong spin-orbit coupling are candidate hosts as well. Two signatures could identify the tubes in experiment: the lateral offset between the cores at the top and the bottom of the film, close to $(N-1)\,a/\sqrt3$ (e.g., $3.9\,a$ for $N=8$), accessible by combining spin-polarized scanning tunneling microscopy with depth-sensitive techniques, and the field dependence of the tube size, which reveals the sign of the interlayer coupling.

\section*{Data availability}
The data that support the findings of this article are not publicly available. The data are available from the authors upon reasonable request.

\begin{acknowledgments}
Funding has been provided by the Priority Programme SPP 2137 ``Skyrmionics'' (Project LO 1659/8-1) of the Deutsche Forschungsgemeinschaft (DFG). We also acknowledge funding through Project No.~328545488 -- CRC/TRR 227, Project No.~B12, and by the German Excellence Strategy -- EXC 3112/1 -- 533767171 (Center for Chiral Electronics). The authors disclose the use of AI tools to assist with drafting and refining portions of the manuscript based on author-provided scientific ideas and context that were critically reviewed, verified, and revised.
\end{acknowledgments}

\appendix

\section{Gauge mapping}\label{app:gauge}

Write $\VEC{S}_i^{(l)} = (-1)^l\,\VEC{S}_i'^{(l)}$. For $i,j$ in the same layer, $\VEC{S}_i\cdot\VEC{S}_j=\VEC{S}'_i\cdot\VEC{S}'_j$, $\VEC{S}_i\times\VEC{S}_j=\VEC{S}'_i\times\VEC{S}'_j$ and $(S_i^z)^2=(S_i'^z)^2$, whereas for $i\in l$, $j\in l+1$, $\VEC{S}_i\cdot\VEC{S}_j=-\VEC{S}'_i\cdot\VEC{S}'_j$ and $S_i^z=(-1)^l S_i'^z$. Inserting into Eq.~\eqref{eq:H} gives Eq.~\eqref{eq:gauge}. The same argument applies to each interface separately: reversing all layers above interface $(l,l+1)$ changes the sign of $J_\perp^{(l,l+1)}$ only. Since $\mathcal{U}$ is an isometry of the configuration space, it maps stationary points onto stationary points, preserves their Hessian spectra and maps geodesic minimum energy paths onto minimum energy paths with identical energy profiles. Energies, structures, Hessian spectra, minimum energy paths and barriers are therefore identical for $\pm\Jp$ at $B=0$. The mapping is, however, a statement about the energy landscape only. In the LLG equation, $\mathcal{U}$ reverses both the spins and their effective field in the odd layers, so that the damping term is mapped correctly but the precessional term changes its sign there. Spin-wave frequencies, as for ferromagnetically and antiferromagnetically coupled layers in general, and the dynamical factor of the attempt frequency in harmonic transition-state theory~\cite{Bessarab2019,Potkina2020} are therefore in general different for the two signs; the entropic factor, a ratio of Hessian determinants, is the same. We verified Eq.~\eqref{eq:gauge} for random non-collinear configurations, where both energies agree to machine precision.

\section{Single-$q$ energy of the multilayer}\label{app:spiral}

Consider a planar spiral $\VEC{S}_i^{(l)}=\hat{\VEC{e}}_1\cos(\VEC{q}\cdot\VEC{r}_i+\phi_l)+\hat{\VEC{e}}_2\sin(\VEC{q}\cdot\VEC{r}_i+\phi_l)$ with the same $\VEC{q}$ in all layers and a phase $\phi_l$ per layer. With every bond counted twice, the intralayer exchange contributes $-J_\parallel(\VEC{q})$ per spin. The interlayer partners of a spin in layer $l+1$ are at in-plane positions $\VEC{r}_i+\VEC{r}_{0j}$, so that the interface $(l,l+1)$ contributes $-2J_\perp^{(l,l+1)}\,\mathrm{Re}[\gamma(\VEC{q})e^{i(\phi_l-\phi_{l+1})}]$ per spin of one layer. Choosing each phase difference such that this term equals $-2|J_\perp^{(l,l+1)}||\gamma(\VEC{q})|$, which is always possible since the layers form a chain, and dividing by the $N$ spins per column yields Eq.~\eqref{eq:spiral}. Equation~\eqref{eq:spiral} neglects the DMI, which favors chiral spirals and shifts the instability to smaller coupling with increasing $D_3$ (Fig.~\ref{FIGphase}). For the RW-AFM state ($\VEC{q}$ at M, $|\gamma|=1$, collinear along $\hat{\VEC{z}}$) the anisotropy adds $-K$ per spin, for a planar spiral containing $\hat{\VEC{z}}$ only $-K/2$. Comparing $\min_{\VEC{q}}E(\VEC{q})-K/2$ with $E(\mathrm{M})-K$ gives the instability at $\bar J_\perp=1.73\,|J_1|$ for $K/|J_1|=0.024$ and $1.60\,|J_1|$ for $K=0$ ($J_2/|J_1|=-0.2$, $J_3/|J_1|=0.2$). In the FM state $|\gamma(0)|=3$, in the N\'eel state $\gamma=0$, so that the interlayer coupling enlarges the FM phase and suppresses the N\'eel phase (Appendix~\ref{app:gs}).

\section{Line energy of straight domain walls}\label{app:wall}

The wall bounding a tube separates two rotational domains of the RW-AFM state that differ by the reversal of two of the four $J_3$ sublattices; walls of this kind have been imaged in Mn/Re(0001)~\cite{Spethmann2021}. We compute its line energy in periodic strips of $200\times8\times N$ or $72\times72\times N$ spins containing two parallel walls, relative to the uniform state relaxed at the same field, $\sigma=(E_\mathrm{strip}-E_\mathrm{uniform})/(2LN)$ per layer, where $L$ is the wall length. These small systems are relaxed to a torque below $10^{-6}\,|J_1|$ with an independent implementation of Eq.~\eqref{eq:H} that uses the same pair list as the \textsc{Spirit} input and reproduces the \textsc{Spirit} energies of relaxed tubes to $10^{-13}\,|J_1|$ per spin. Three orientations are inequivalent: at $\pm60^\circ$ to the RW rows and along the rows. At zero field and $D_3/|J_1|=0.03$, $\sigma=0.154\,|J_1|/a$ for the softest ($60^\circ$), $0.17$--$0.19\,|J_1|/a$ for the $-60^\circ$ and $0.22$--$0.25\,|J_1|/a$ for the row orientation, independent of the sign of $\Jp$. For the softest orientation $\sigma=(0.479-10.85\,D_3/|J_1|)\,|J_1|/a$ per layer, identical to five digits for the monolayer and for $N=3$ with $|\Jp|/|J_1|=0.1$--$2.3$, since this wall is the same in every layer; it vanishes at $D_3/|J_1|=0.0442$. The $-60^\circ$ wall follows at $0.0458$--$0.0477$, and the wall along the rows remains positive up to $D_3/|J_1|=0.05$, which is why an expanding tube evolves into stripe domains rather than into a circular bubble. In a field the walls are computed with the same strips at fixed $B$ (Fig.~\ref{FIG4}b).

\section{Spirit input and conventions}\label{app:spirit}

The model is implemented with the \texttt{heisenberg\_pairs} Hamiltonian of \textsc{Spirit}. The lattice vectors are $\VEC{a}_1=a(1,0,0)$ and $\VEC{a}_2=a(-\tfrac12,\tfrac{\sqrt3}{2},0)$, at $120^\circ$ to each other, and $\VEC{a}_3=a(0,0,\sqrt{2/3})$, the ideal fcc interlayer distance, which enters only the geometry and not the energy. The $N$ layers enter as a basis of $N$ atoms, one per layer, at the fractional positions $(-\tfrac{l}{3},\tfrac{l}{3},l)$, $l=0,\dots,N-1$, i.e., $(0,0,0)$, $(-\tfrac13,\tfrac13,1)$, $(-\tfrac23,\tfrac23,2)$, \dots. An atom of layer~$l$ couples to the atoms of layer~$l+1$ in the unit cells at the offsets $(1,0)$, $(0,0)$ and $(0,-1)$, which form a triangle of side $a$ centered on it, so that every atom lies above the centroid of its three interlayer partners in the layer below. With the common choice $\VEC{a}_2=a(\tfrac12,\tfrac{\sqrt3}{2},0)$ at $60^\circ$, the same fractional positions would not lie above the triangle centers. Every bond is listed in both directions, and \textsc{Spirit} treats each listed line as a separate term. Because the bond counting directly sets the ratio of anisotropy to exchange, we checked this explicitly: evaluating the residual torque $|\VEC{S}_i\times\partial E/\partial\VEC{S}_i|$ of relaxed \textsc{Spirit} states (monolayer AFM skyrmion at $B=0$--$20$~T, force convergence $10^{-9}$) with the pair terms weighted as in the three possible counting conventions, only this one gives a torque at the precision of the stored states (largest value $6\times10^{-6}\,|J_1|$), compared with $0.15$--$1.2\,|J_1|$ for the other two.
 The input therefore realizes Eq.~\eqref{eq:H} with every bond counted twice, and the listed values ($J_1=-1$~meV, $J_2$, $J_3$, $D_3$, $J_\perp$ and $K=0.024$~meV) are directly the parameters of Eq.~\eqref{eq:H}, so that energies in meV equal energies in units of $|J_1|$.

For the monolayer, the individual contributions to the collapse barrier agree closely with those of Ref.~\cite{Aldarawsheh2023model} (DMI $+4.36$ vs.\ $+4.33$, anisotropy $-2.58$ vs.\ $-2.53$, exchange $-1.71$ vs.\ $-1.71\,|J_1|$). Since the barrier is a small difference of terms of several $|J_1|$, deviations of a few $0.01\,|J_1|$ in these contributions translate into a comparable uncertainty of the barrier, which explains the difference between $0.064$ and $0.055\,|J_1|$.

The convention matters for the monolayer as well: if each bond were counted only once, the anisotropy $K/|J_1|=0.024$ would be twice as large relative to the exchange, and the AFM skyrmion would collapse at $D_3/|J_1|=0.03$. With bonds counted twice, the monolayer AFM skyrmion is stable at these parameters (Sec.~\ref{sec:model}).

\section{Sign combinations of the interlayer coupling}\label{app:signs}

Appendix~\ref{app:gauge} proves the gauge mapping, Eq.~\eqref{eq:gauge}; here we test it in the simulations. Table~\ref{tab:signs} lists the stability limits of the tube in a three-layer film for all four sign combinations of the two interface couplings. The four sets of limits are identical, and each agrees with the spiral instability of Eq.~\eqref{eq:spiral} for the part of the stack that becomes unstable.

\begin{table*}[tbp]
\caption{Stability limits of a single AFM skyrmion tube in a three-layer film ($J_2/|J_1|=-0.2$, $J_3/|J_1|=0.2$, $D_3/|J_1|=0.03$, $K/|J_1|=0.024$). Given are the last stable and the first unstable coupling in the simulations, the final state beyond the limit and the limit predicted by Eq.~\eqref{eq:spiral} for the subsystem that becomes unstable. The results are identical for all four sign combinations $(J_\perp^{(12)},J_\perp^{(23)})=(\pm,\pm)$, as required by Eq.~\eqref{eq:gauge}. All couplings in units of $|J_1|$.}
\label{tab:signs}
\begin{ruledtabular}
\begin{tabular}{lcccc}
varied coupling & last stable & first unstable & final state & Eq.~\eqref{eq:spiral} \\
\hline
$|J_\perp^{(12)}|=|J_\perp^{(23)}|$ & $2.5$ & $2.6$ & spin spirals & $2.60$ (trilayer) \\
$|J_\perp^{(12)}|$ only, $|J_\perp^{(23)}|=0.2$ & $3.3$ & $3.4$ & collapse to RW-AFM & $3.46$ (bilayer 1--2) \\
\end{tabular}
\end{ruledtabular}
\end{table*}

\section{Ground-state phase diagram of the multilayer}\label{app:gs}

This appendix gives details on the ground-state calculations of Fig.~\ref{FIGgs} and Sec.~\ref{sec:limit}.

Equation~\eqref{eq:spiral} rests on the assumption that all layers are in the same single-$q$ state. Whether this holds can only be decided numerically, so we computed the full diagrams of Fig.~\ref{FIGgs}a--d with \textsc{Spirit}. On the $41\times36$ grid with spacing $0.1\,|J_1|$, the monolayer and the $N=3$ film were relaxed ($150\times150$ cells, $D_3=K=0$) from eight starting states each, namely the analytical optimum, the two next-best single-$q$ spirals, the FM, N\'eel and RW-AFM states and two random configurations, and the lowest result was kept. For the monolayer, \textsc{Spirit} reproduces the analytical ground-state energy at all $1476$ points. For the films, it finds no lower state wherever Eq.~\eqref{eq:spiral} predicts the RW-AFM state, so that the RW-AFM boundaries are confirmed within the grid resolution at all couplings; an earlier, coarser check for $N=6$ gives the same result. The finer cut of Fig.~\ref{FIGgs}e ($2601$ points) locates the transition from the RW-AFM state to the spiral at $J_3/|J_1|=0.2$ between $\bar J_\perp/|J_1|=1.60$ and $1.65$, consistent with the planar-spiral limit of $1.60\,|J_1|$ for $K=0$. Only directly below the FM phase ($\bar J_\perp\gtrsim2.35\,|J_1|$) does a layer-modulated state replace the RW-AFM state.

Near the boundary of the FM phase and along a few lines inside the spiral region, films with $N\ge3$ host slightly lower layer-modulated states, in which the outer layers, which have only one interlayer neighbor, order differently from the inner ones. These states never occur in the RW-AFM region and are shown with the color of the adjacent single-$q$ phase.

\section{Layer-resolved DMI and anisotropy}\label{app:layers}

Tables~\ref{tab:dmi} and \ref{tab:K} complement Sec.~\ref{sec:confined}. Starting from a relaxed tube in a three-layer film, we redistributed the DMI or the anisotropy among the layers and integrated the LLG equation with damping until the tube had relaxed again; the tables list the resulting states.

\emph{Five-layer film.} For $N=5$ we concentrated the whole DMI of the reference tube in the bottom layer, $D_3^{(1)}=0.15\,|J_1|$ and $D_3^{(l)}=0$ for $l=2,\dots,5$, so that $\bar D_3=0.03\,|J_1|$ is unchanged, and relaxed the tubes of Fig.~\ref{FIG3} again. For $|\Jp|=0.2\,|J_1|$ the tube does not survive. It unwinds from the top, first in layers $3$--$5$ and then in layer $2$, and a small skyrmion of radius $R=2.6\,a$ remains in the bottom layer, while layers $2$--$5$ return to the uniform RW-AFM state. With five times the reference DMI, the bottom layer alone lies far above the upper boundary of the tube window; the staggered exchange field of the uniform second layer (Sec.~\ref{sec:confined}), which acts on the reversed interior, keeps this skyrmion small. For $|\Jp|=|J_1|$ the tube survives in all five layers but becomes conical, with layer radii of $7.9$, $7.3$, $6.9$, $6.6$ and $6.5\,a$ from the bottom to the top layer. Damped LLG and velocity projection in \textsc{Spirit} give the same two states, and so does the independent implementation of Appendix~\ref{app:wall}.

\begin{table*}[tbp]
\caption{Relaxed AFM skyrmion tube ($N=3$, $J_\perp^{(12)}=J_\perp^{(23)}$) after redistributing the DMI among the layers ($K/|J_1|=0.024$ in every layer), ordered by the total DMI $\sum_l D_3^{(l)}$. The first line is the reference case. $R$ is the radius averaged over the layers; with the DMI concentrated in layer 1 and $|\Jp|=0.2$ the tube is conical (layer radii $6.9$, $5.6$ and $5.1\,a$), whereas for $|\Jp|=1$ it stays almost cylindrical ($7.2$, $6.8$ and $6.7\,a$). Couplings in units of $|J_1|$, radii in units of $a$.}
\label{tab:dmi}
\begin{ruledtabular}
\begin{tabular}{cccccc}
\multicolumn{3}{c}{DMI per layer} & & \multicolumn{2}{c}{result, $R$} \\
\cline{1-3}\cline{5-6}
$D_3^{(1)}$ & $D_3^{(2)}$ & $D_3^{(3)}$ & $\sum_l D_3^{(l)}$ & $|\Jp|=0.2$ & $|\Jp|=1$ \\
\hline
$0.03$ & $0.03$ & $0.03$ & $0.09$ & tube, $6.4$ & tube, $6.9$ \\
$0.09$ & $0$ & $0$ & $0.09$ & conical, $5.9$ & tube, $6.9$ \\
$0.085$ & $0$ & $0$ & $0.085$ & collapse & tube, $5.6$ \\
$0.08$ & $0$ & $0$ & $0.08$ & collapse & collapse \\
$0.07$ & $0$ & $0$ & $0.07$ & collapse & collapse \\
$0.06$ & $0$ & $0$ & $0.06$ & collapse & collapse \\
$0.03$ & $0.03$ & $0$ & $0.06$ & collapse & collapse \\
$0.03$ & $0$ & $0$ & $0.03$ & collapse & collapse \\
\end{tabular}
\end{ruledtabular}
\end{table*}

\begin{table*}[tbp]
\caption{Relaxed AFM skyrmion tube ($N=3$, $J_\perp^{(12)}=J_\perp^{(23)}$) after redistributing the anisotropy among the layers ($D_3/|J_1|=0.03$ in every layer). The first line is the reference case. $R$ is the radius averaged over the layers; it varies by less than $0.2\,a$ between the layers. Couplings in units of $|J_1|$, radii in units of $a$.}
\label{tab:K}
\begin{ruledtabular}
\begin{tabular}{cccccc}
\multicolumn{3}{c}{anisotropy per layer} & & \multicolumn{2}{c}{result, $R$} \\
\cline{1-3}\cline{5-6}
$K^{(1)}$ & $K^{(2)}$ & $K^{(3)}$ & $\sum_l K^{(l)}$ & $|\Jp|=0.2$ & $|\Jp|=1$ \\
\hline
$0.024$ & $0.024$ & $0.024$ & $0.072$ & tube, $6.4$ & tube, $6.9$ \\
$0.072$ & $0$ & $0$ & $0.072$ & tube, $7.4$ & tube, $7.1$ \\
$0$ & $0$ & $0.072$ & $0.072$ & tube, $7.4$ & tube, $7.1$ \\
$0.036$ & $0.036$ & $0$ & $0.072$ & tube, $6.7$ & tube, $7.0$ \\
$0.06$ & $0$ & $0$ & $0.06$ & tube, $10.9$ & tube, $10.2$ \\
$0.084$ & $0$ & $0$ & $0.084$ & collapse & tube, $4.9$ \\
\end{tabular}
\end{ruledtabular}
\end{table*}

\section{Boundaries of the tube phase diagram}\label{app:phasedetail}

The diagram of Fig.~\ref{FIGphase} combines $932$ \textsc{Spirit} relaxations on a grid of $31$ couplings and $32$ DMI values, refined to steps of $0.0005$--$0.001\,|J_1|$ at the boundaries. All relaxations start from a straight single tube in the same box of $250\times250$ cells. A smaller box of $100\times100$ cells, which we checked for $D_3/|J_1|\le0.038$, gives the same phases and radii within $3\%$.

\emph{Convergence near the upper boundary.} Close to the upper boundary the tubes are very large and elongate only slowly, so the standard iteration limit of $3\times10^5$ steps is not sufficient there. We continued every relaxation in this region that had reached the limit by $2\times10^6$ further steps, starting from its final state, and where necessary a second time. About a quarter of these large tubes then turned into elongated tubes or domains. Their residual torque stays at $10^{-7}$--$10^{-5}\,|J_1|$ per spin, above the convergence criterion, while the radius still grows by $10$--$30\,a$ between two continuations. As $\sigma\to0$, the energy landscape becomes nearly flat, and the elongation slows down accordingly. Above the boundary, elongated skyrmions and stripe domains are thus not stationary states but snapshots of the same unconverged elongation.

\emph{Upper boundary.} After the continuations, the last round tube lies at $D_3/|J_1|=0.0437$ for $|\Jp|\le0.5\,|J_1|$ and at $0.0442$ for $|\Jp|=0.6$--$1.25\,|J_1|$, where the tubes at the same DMI are also larger ($R=40$--$45\,a$ at $D_3/|J_1|=0.044$). It stays at $0.0442$ for $|\Jp|=1.6$ and $1.75\,|J_1|$ and drops to $0.0437$ at $1.9\,|J_1|$ and to $0.0432$ at $|\Jp|=2$--$2.1\,|J_1|$. The exception is $|\Jp|=1.4$--$1.5\,|J_1|$, where round tubes with radii of $80$--$90\,a$ persist up to $D_3/|J_1|=0.045$ even after more than $2\times10^6$ steps;  since they fill a large part of the simulation box, the boundary is uncertain there by about $0.001\,|J_1|$. For weak coupling, stripe domains appear from $D_3/|J_1|\approx0.0515$ on, and for $|\Jp|\gtrsim0.9\,|J_1|$ they appear irregularly also at smaller DMI.

\emph{Lower boundary.} The first DMI with a stable tube is $D_3/|J_1|=0.030$ ($|\Jp|\le0.2\,|J_1|$), $0.029$ ($0.25$--$0.5\,|J_1|$), $0.028$ ($0.6$--$1.0\,|J_1|$), $0.027$ ($1.1$--$1.6\,|J_1|$), $0.026$ ($1.75$--$2.1\,|J_1|$), $0.025$ ($2.2$--$2.3\,|J_1|$), $0.024$ ($2.4$--$2.45\,|J_1|$), $0.022$ ($2.5$--$2.55\,|J_1|$) and $0.020$ ($2.6\,|J_1|$). The steps are nearly equidistant in $\log|\Jp|$ up to $|\Jp|\approx2\,|J_1|$ and become much denser close to the spiral instability.

\emph{Closing of the window near the spiral instability.} The largest DMI with a round tube drops from $0.0432\,|J_1|$ at $|\Jp|=2\,|J_1|$ to $0.040$ ($2.2$--$2.4\,|J_1|$), $0.036$ ($2.45\,|J_1|$), $0.033$ ($2.5\,|J_1|$), $0.028$ ($2.55\,|J_1|$) and $0.022\,|J_1|$ ($2.6\,|J_1|$), where only tiny tubes ($R\approx3$--$4\,a$) survive.

\section{Tube window in the $D_3$--$K$ plane}\label{app:DK}

\begin{figure*}[tbp]
\centering
\includegraphics[width=0.8\textwidth]{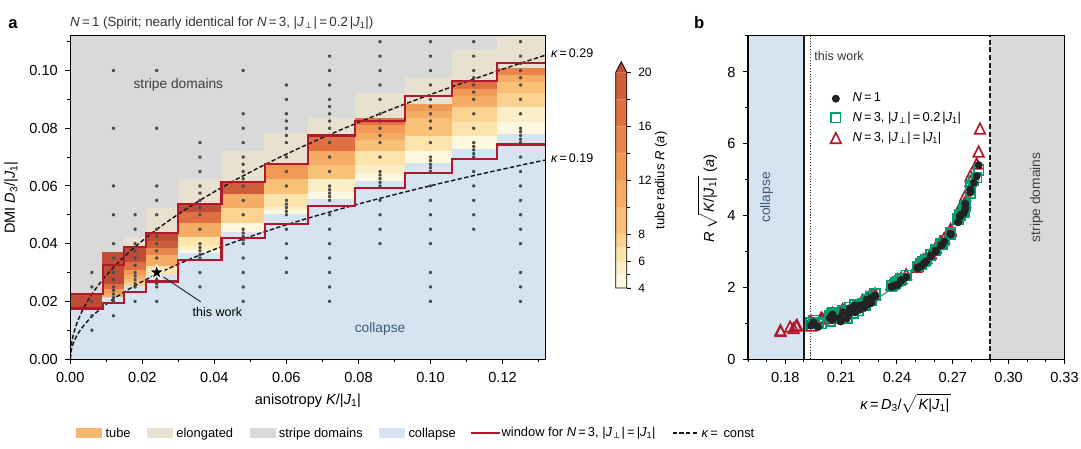}
\caption{\textbf{Dependence on DMI and anisotropy.} \textbf{a},~Final state after relaxing a single AFM skyrmion in the monolayer as a function of $K$ and $D_3$ ($J_2/|J_1|=-0.2$, $J_3/|J_1|=0.2$), cf.\ Fig.~1F of Ref.~\cite{Aldarawsheh2023model}. Each computed point (small dots) fills the cell bounded by the midpoints to its neighbors; in the tube region the color gives the radius. The results for $N=3$ and $|J_\perp|=0.2\,|J_1|$ are nearly identical (8 of 204 points differ, all at the boundaries); the red line encloses the tube window for $N=3$ and $|J_\perp|=|J_1|$, whose lower boundary lies one to two grid steps lower. Dashed lines: $D_3=\kappa\sqrt{K|J_1|}$ for $\kappa=0.19$ and $0.29$. The star marks the parameters used in this work. \textbf{b},~Radius in units of the anisotropy length, $R\sqrt{K/|J_1|}$, vs.\ $\kappa=D_3/\sqrt{K|J_1|}$ for all tubes of the three data sets; the gray line is a guide to the eye, the dotted line marks the parameters of this work. All $631$ points are \textsc{Spirit} relaxations with the same box of $250\times250$ cells.}
\label{FIGDK}
\end{figure*}

To connect directly to the monolayer, we also varied the anisotropy over $0.006\le K/|J_1|\le0.125$ together with $0.01\le D_3/|J_1|\le0.11$, for $N=1$ and for $N=3$ with $|\Jp|=0.2\,|J_1|$ and $|J_1|$ (Fig.~\ref{FIGDK}; $631$ relaxations, $209$--$212$ per data set, all with $250\times250$ cells, refined to steps of $0.00125$--$0.0025$ in $D_3$ at both boundaries). As in Ref.~\cite{Aldarawsheh2023model}, the AFM skyrmion exists in a narrow band of the $D_3$--$K$ plane that follows $D_3\propto\sqrt{K}$. Two critical values of $\kappa=D_3/\sqrt{K|J_1|}$ describe its boundaries well: below $\kappa\approx0.19$ the tube collapses, above $\kappa\approx0.28$--$0.29$ it turns into elongated skyrmions or stripe domains. The upper boundary is constant within the grid resolution ($\kappa=0.276$--$0.290$ for $0.018\le K/|J_1|\le0.125$). The lower one rises from $\kappa\approx0.19$ at $K/|J_1|=0.018$--$0.036$ to $0.22$ at $0.125$, a lattice effect that grows as the tube shrinks. At small anisotropy the tubes near the upper boundary become very large ($R\approx37\,a$ at $K/|J_1|=0.006$, $D_3/|J_1|=0.02$), and a sufficiently large box is essential: with $100\times100$ cells these tubes turn into stripe domains, and the window appears narrower than it is.

Within the band, all radii fall onto a single curve once $R$ is measured in units of the anisotropy length, $R\sqrt{K/|J_1|}$, and plotted against $\kappa$ [Fig.~\ref{FIGDK}b], for the monolayer and the three-layer film alike. This is the scaling of a continuum skyrmion, whose shape is set by the ratio $D/\sqrt{AK}$ of DMI, exchange stiffness $A$ and anisotropy. With $\kappa=0.194$, the parameters of this work lie just above the lower boundary.

The interlayer coupling changes this picture only at the edges. For $|\Jp|=0.2\,|J_1|$ the outcome differs from the monolayer at just $8$ of $204$ common parameter pairs, all directly at the boundaries: at $5$ points of the lower boundary a small tube ($R=3.6$--$4.5\,a$) survives where the monolayer skyrmion collapses, and at $3$ points of the upper boundary the tube is elongated where the monolayer forms stripe domains. For $|\Jp|=|J_1|$ the outcome differs at $17$ of $175$ common pairs, $13$ of them at the lower boundary, which moves down by one to two grid steps for all $K$ [red line in Fig.~\ref{FIGDK}a], to $\kappa\approx0.17$--$0.18$ for $K/|J_1|\le0.024$ and $0.21$ at $K/|J_1|=0.125$. The upper boundary stays at the monolayer value within one grid step. The coupling thus leaves the scaling intact and widens the stability window towards small DMI. At a given average coupling, the lower boundary shifts by a similar amount, $1.5$--$3.7\times10^{-3}\,|J_1|$, for $N=2$, $3$, $4$ and $10$, with a weak residual dependence on the thickness (Fig.~\ref{FIGDKN}), in line with Fig.~\ref{FIGphase}. Our results are therefore representative of the whole band and not tied to the particular value of $K$.

\section{Dependence on the film thickness}\label{app:thick}

\subsection{Ground states for $N=2$, $4$ and $10$}\label{app:gsN}

We compared the \textsc{Spirit} ground-state scans for $N=2$, $3$, $4$ and $10$ at equal average couplings $\bar J_\perp=|J_\perp|(N-1)/N$, i.e., at $|J_\perp|/|J_1|=1$, $2$, $3$ ($N=2$), $0.75$, $1.5$, $2.25$ ($N=3$), $0.667$, $1.333$, $2$ ($N=4$) and $0.556$, $1.111$, $1.667$ ($N=10$), with the grid and starting states of Appendix~\ref{app:gs} but $72\times72$ cells. The single-$q$ phases and their boundaries coincide for all $N$, as Eq.~\eqref{eq:spiral} predicts. Thickness enters only through the layer-modulated states of Appendix~\ref{app:gs}, which are absent in the bilayer and appear for $N\ge3$ along the same boundaries and leave the RW-AFM region untouched.

\subsection{Tube phase diagram for $N=2$ and $10$}\label{app:phaseN}

We compared the boundaries of the tube window for $N=2$, $3$ and $10$ as functions of the average coupling $\bar J_\perp$ ($K=0.024\,|J_1|$, $250\times250$ cells). For $N=2$ and $10$ we chose $|\Jp|=\bar J_\perp N/(N-1)$ so that $\bar J_\perp$ matches the couplings of the $N=3$ grid of Fig.~\ref{FIGphase}, and for $N=3$ we use only the points of this common grid. Each lower boundary is placed midway between the last point without and the first point with a tube, each upper one midway between the last tube of the contiguous window and the next point. Three runs of the $N=10$ set at large $D_3$, far above the window, did not finish within the time limit and are omitted.

The lower boundaries of $N=3$ and $N=10$ agree within one grid step at all couplings, with $N=3$ marginally the lowest; for $N=2$ it lies at most one step higher up to $\bar J_\perp=|J_1|$ and up to two steps ($0.002\,|J_1|$) higher at $\bar J_\perp=1.17$--$1.67\,|J_1|$, and for $\bar J_\perp\le0.13\,|J_1|$ all $3\times21$ outcomes and radii coincide. Near the upper boundary we again continued the relaxations that had reached the iteration limit (Appendix~\ref{app:phasedetail}; $31$ runs for $N=10$, $89$ for $N=2$ and $3$). The upper boundaries of the three films then agree within one grid step up to $\bar J_\perp=1.33\,|J_1|$, with a single exception for $N=10$ at $\bar J_\perp=1.17\,|J_1|$. For $\bar J_\perp=1.47$--$1.6\,|J_1|$ the boundary of $N=10$ lies one to two steps higher; the tubes there have radii of $80$--$90\,a$ and are still growing, so this difference is an upper bound.

\subsection{Tube window in the $D_3$--$K$ plane for $N=2$, $4$ and $10$}\label{app:DKN}

\begin{figure*}[tbp]
\centering
\includegraphics[width=0.85\textwidth]{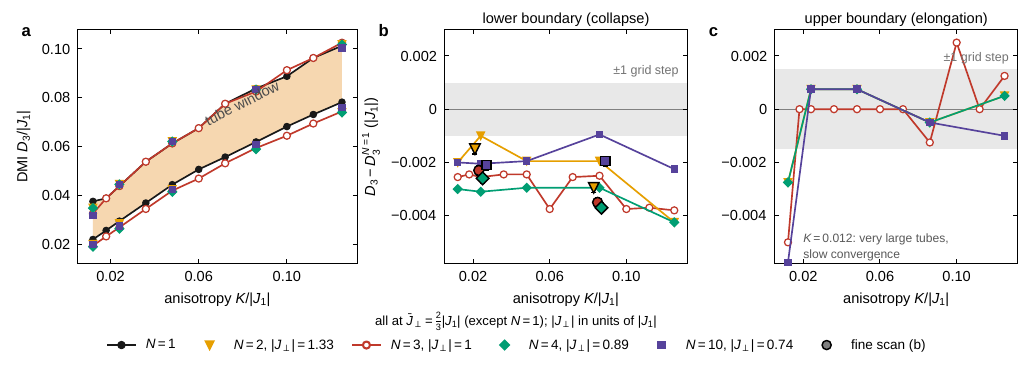}
\caption{\textbf{Tube window in the $D_3$--$K$ plane for different thicknesses.} \textbf{a},~Lower and upper boundaries of the tube window for $N=1$ (filled circles, shaded window), $N=3$ at $|J_\perp|=|J_1|$ (open circles, from Fig.~\ref{FIGDK}), and $N=2$, $4$, $10$ at the same average coupling $\bar J_\perp=\tfrac23\,|J_1|$. \textbf{b},~\textbf{c},~Shift of the lower and upper boundary relative to the monolayer; the gray band marks $\pm1$ grid step. Large symbols with black edges in \textbf{b}: fine scan with a step of $0.00025\,|J_1|$, adiabatic existence limit (shifted horizontally for clarity). Boundaries are placed midway between the last point without and the first point with a tube.}
\label{FIGDKN}
\end{figure*}

To test whether the widening of the tube window in Fig.~\ref{FIGDK} depends on the thickness, we located both boundaries also for $N=2$, $4$ and $10$ at the average coupling of the $N=3$ window in Fig.~\ref{FIGDK}, $\bar J_\perp=\tfrac23\,|J_1|$ ($|\Jp|/|J_1|=1.33$, $0.89$ and $0.74$), at five anisotropies ($228$ relaxations, $250\times250$ cells, steps of $0.001$ and $0.0015\,|J_1|$ at the lower and upper boundary). As Fig.~\ref{FIGDKN} shows, the lower boundary lies $0.001$--$0.004\,|J_1|$ below the monolayer boundary for all thicknesses, as it does for $N=3$ ($0.0025$--$0.004\,|J_1|$).

Between the thicknesses, the boundaries differ by only one to two steps of this scan. To resolve these differences, we repeated the lower boundary with a four times finer step of $0.00025\,|J_1|$ for $N=1,2,3,4,10$ at $K/|J_1|=0.024$ and $0.086$ ($170$ relaxations; large symbols in Fig.~\ref{FIGDKN}b). On this grid every scan switches from collapse to tube at a single, sharp point. Close to the boundary, however, the outcome can depend on the starting configuration: all scans start from a straight tube of radius $6.5\,a$, whereas the smallest metastable tubes have radii of only $4.5$--$5\,a$. Starting instead from a radius of $8\,a$, tubes survive one to two steps lower for $N=1$, $2$ and $10$, while the LBFGS solver reproduces the boundaries of the default solver.

The existence limit itself is best determined adiabatically, which we did at both anisotropies: a relaxed tube is followed to decreasing $D_3$ in steps of $0.00025\,|J_1|$, each relaxation starting from the tube of the previous step, until it collapses. For all thicknesses, this limit agrees at $K/|J_1|=0.024$ with the lowest tube found from either start and at $K/|J_1|=0.086$ with the fine scan from the standard start. At $K/|J_1|=0.024$ it lies below the monolayer limit, $D_3/|J_1|=0.0293$, by $1.50$, $2.30$, $2.60$ and $2.10\times10^{-3}\,|J_1|$ for $N=2,3,4,10$ (uncertainty $\pm0.18\times10^{-3}\,|J_1|$), and the last tubes before the collapse have radii of $4.5$--$5.1\,a$ for all $N$. At $K/|J_1|=0.086$ the shifts are $2.95$, $3.50$, $3.70$ and $1.95\times10^{-3}\,|J_1|$, with last tubes of radius $3.5$--$4.0\,a$.

Most of the widening, $1.5$--$3.7\times10^{-3}\,|J_1|$ for every $N\ge2$, is thus accounted for by the average coupling. A residual thickness dependence of about $1\times10^{-3}\,|J_1|$ remains: the window is widest for $N=3$ and $4$ and narrowest for the bilayer (at large anisotropy for $N=10$). This is to be expected, since for $N\ge3$ the layers of a stack are no longer equivalent (surface layers have one neighbor, inner layers two), and $\bar J_\perp$ cannot capture the stability of the core exactly. The start dependence further implies that the lower boundaries of the coarser scans in Figs.~\ref{FIGphase} and \ref{FIGDK} may lie up to $0.0005\,|J_1|$ too high, less than their grid step. The upper boundary agrees with the monolayer within one grid step except at $K/|J_1|=0.012$, where the tubes near the boundary are very large, elongated and round tubes alternate (for $N=10$) and the relaxations reach the iteration limit, so that this point is not converged. At a given average coupling, the tube window therefore depends only weakly on the thickness.

\section{Additional checks}\label{app:checks}

\emph{Finite-size effects for large tubes.} At $D_3/|J_1|=0.04$ the tubes reach $R\approx18\,a$, large enough that the simulation box might limit them. It does not: for $N=3$ the radius changes from $18.0\,a$ ($100\times100$ cells) to $18.7\,a$ and $18.5\,a$ ($150\times150$ and $200\times200$) for $|\Jp|=0.2\,|J_1|$, and from $18.5\,a$ to $19.0\,a$ and $19.1\,a$ for $|\Jp|=|J_1|$, i.e., by at most $3\%$.

\emph{Field protocol.} The elliptical deformation in a field could in principle depend on how the field is applied. We therefore also ramped the field from the relaxed zero-field state in steps of $1$~T up to $20$~T and back to zero, each step starting from the previous state. For both $N=1$ and $N=3$ ($|\Jp|=0.2\,|J_1|$) this protocol yields the same states as the independent relaxations, with energies that agree within $3\times10^{-8}\,|J_1|$ per spin, and no hysteresis. In this model, a round AFM skyrmion is therefore not metastable above $1$~T.

\emph{Mixed signs of the interlayer coupling in a field.} The high expansion threshold of antiferromagnetically stacked tubes survives only if every interface is antiferromagnetic. In stacks with mixed signs, the ferromagnetically coupled interface sets the threshold, not the average: for $N=3$ we find $9.5$~T for $(J_\perp^{(12)},J_\perp^{(23)})=(+1,-1)\,|J_1|$, $9.0$~T for $(+1,-0.2)\,|J_1|$ and $14.5$~T for $(+0.2,-1)\,|J_1|$, to be compared with the zeros of $\sigma$ at $8.5$ and $10.6$~T for purely ferromagnetic and at $51$--$56$~T for purely antiferromagnetic stacking. For $(+0.2,-1)\,|J_1|$ itself, $\sigma$ vanishes between $14.4$ and $14.8$~T, and the background is canted but not flopped there (Sec.~\ref{sec:field}); the strong antiferromagnetic interface thus raises the threshold of the weak ferromagnetic one by a few tesla, but not to the antiferromagnetic value. In an $N=5$ film, a single ferromagnetic interface among four, $(-1,-1,+1,-1)\,|J_1|$, is enough to bring the threshold down to $13.8$~T, whereas the purely antiferromagnetic stack does not expand at all in this field range (Sec.~\ref{sec:field}).

\emph{Domain-wall energy at zero field.} The line energy of a straight wall between the two RW-AFM domains inside and outside the tube was computed as described in Appendix~\ref{app:wall}, at $B=0$ and $0.040\le D_3/|J_1|\le0.050$. In this range it decreases linearly with the DMI. For the softest orientation ($60^\circ$ to the rows), $\sigma=(0.479-10.85\,D_3/|J_1|)\,|J_1|/a$ per layer, identical to five digits for the monolayer and for $N=3$ with $|\Jp|/|J_1|=0.1$, $0.5$, $1$, $1.5$, $2$ and $2.3$; it vanishes at $D_3/|J_1|=0.0442$, the upper boundary of the tube window (Fig.~\ref{FIGphase}). The same linear law also holds at $D_3/|J_1|=0.03$, the value of the field calculations in Fig.~\ref{FIG4}b, where it gives $\sigma=0.154\,|J_1|/a$. The second orientation, at $-60^\circ$, is slightly softened by the interlayer coupling, with $\sigma=0$ at $D_3/|J_1|=0.0477$ (monolayer), $0.0476$ ($|\Jp|=0.1\,|J_1|$), $0.0469$ ($0.5\,|J_1|$) and $0.0458$ ($|J_1|$). For the wall along the rows, $\sigma$ stays positive up to $D_3/|J_1|=0.05$ ($\sigma\approx0.04\,|J_1|/a$ there).

\emph{Stability of the concentric tube.} We determined by perturbation tests (Table~\ref{tab:perturb}) whether the concentric tube of Sec.~\ref{sec:chain} is a local minimum or a saddle point. In each test, every spin of the relaxed concentric tube is rotated randomly by up to $0.05$~rad (three independent seeds) and the state is relaxed again with the same solver. At a local minimum, all seeds return to the concentric tube; at a saddle point, all seeds relax into the interchained tube, which is slightly lower in energy. We tested the leftmost concentric point of every thickness and two points far above the crossover.

\begin{table*}[tbp]
\caption{Perturbation tests of the concentric tube. $|J_\perp^c|$ is the crossover coupling (Fig.~\ref{FIGchain}c; for $N=2$ linearly interpolated between $|J_\perp|=0.5$ and $0.8\,|J_1|$, since the interchained tube is not metastable in between),
 $|J_\perp^c|-|J_\perp|$ the distance below it (negative: above the crossover). ``Seeds'' gives the number of perturbed states that relax into the interchained tube, $\Delta E$ the energy change per spin in this case. Couplings in units of $|J_1|$, $\Delta E$ in units of $10^{-5}\,|J_1|$.}
\label{tab:perturb}
\begin{ruledtabular}
\begin{tabular}{ccccccc}
$N$ & $|J_\perp|$ & $|J_\perp^c|$ & $|J_\perp^c|-|J_\perp|$ & seeds & concentric tube & $\Delta E$ \\
\hline
$2$ & $0.5$ & $0.505$ & $0.005$ & 0/3 & local minimum & -- \\
$3$ & $0.3$ & $0.355$ & $0.055$ & 3/3 & saddle point & $-4.9$ \\
$3$ & $1$ & $0.355$ & $-0.65$ & 0/3 & local minimum & -- \\
$4$ & $0.25$ & $0.298$ & $0.048$ & 0/3 & local minimum & -- \\
$5$ & $0.2$ & $0.267$ & $0.067$ & 3/3 & saddle point & $-7.7$ \\
$6$ & $0.2$ & $0.247$ & $0.047$ & 0/3 & local minimum & -- \\
$7$ & $0.175$ & $0.234$ & $0.059$ & 3/3 & saddle point & $-7.8$ \\
$8$ & $0.175$ & $0.224$ & $0.049$ & 0/3 & local minimum & -- \\
$8$ & $1$ & $0.224$ & $-0.78$ & 0/3 & local minimum & -- \\
$10$ & $0.175$ & $0.211$ & $0.036$ & 0/3 & local minimum & -- \\
$12$ & $0.175$ & $0.203$ & $0.028$ & 0/3 & local minimum & -- \\
$16$ & $0.15$ & $0.194$ & $0.044$ & 3/3 & saddle point & $-7.2$ \\
$20$ & $0.15$ & $0.188$ & $0.038$ & 3/3 & saddle point & $-6.5$ \\
$24$ & $0.15$ & $0.184$ & $0.034$ & 1/3 & marginal & $-6.1$ \\
$32$ & $0.15$ & $0.180$ & $0.030$ & 0/3 & local minimum & -- \\
\end{tabular}
\end{ruledtabular}
\end{table*}

\section{Energy barriers of two-skyrmion tubes}\label{app:chaingneb}

\begin{figure*}[tbp]
\centering
\includegraphics[width=0.9\textwidth]{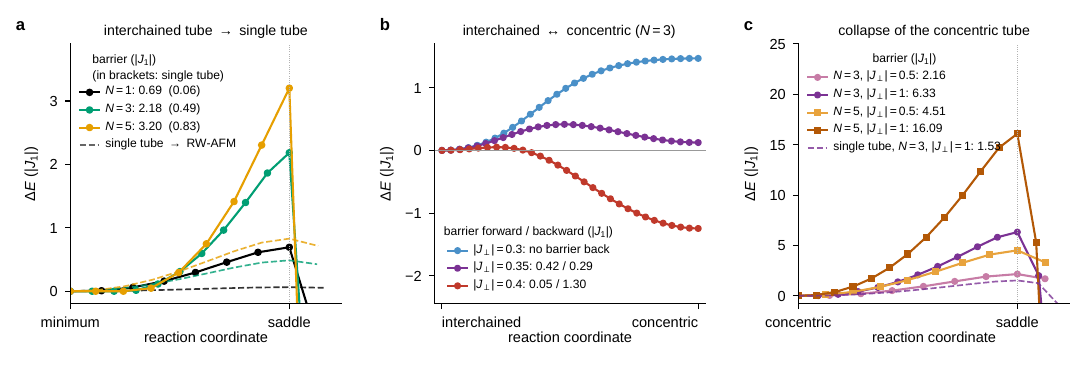}
\caption{\textbf{Energy barriers of two-skyrmion tubes.} \textbf{a},~Minimum energy paths for the loss of one tube of the interchained tube (solid; $N=1,3,5$, $|J_\perp|=0.2\,|J_1|$) compared with the collapse of a single tube (dashed), up to just beyond the saddle point; the reaction coordinate is normalized to place the saddle point at the same position. The legend gives the barriers in $|J_1|$, those of the single tube in parentheses. \textbf{b},~Minimum energy paths between the interchained and the concentric tube for $N=3$ near the crossover $|J_\perp^c|\approx0.35\,|J_1|$; the legend gives the barriers in both directions. \textbf{c},~Minimum energy paths starting from the concentric tube ($N=3,5$; $|J_\perp|=0.5$ and $|J_1|$) towards the single tube, which run through the collapse of the whole texture, compared with the collapse of a single tube (dashed; $N=3$, $|J_\perp|=|J_1|$), up to just beyond the saddle point; the legend gives the barriers.}
\label{FIGchaingneb}
\end{figure*}

For the interchained tube of Sec.~\ref{sec:chain}, the relevant thermally activated process is the loss of one of the two tubes, which leaves a single tube behind. We computed this path for $N=1,3,5$ ($|\Jp|=0.2\,|J_1|$), again from a simultaneous and a sequential initial path, which converge to the same minimum energy path (Fig.~\ref{FIGchaingneb}a). Rather than unwinding independently, the two tubes shrink together until only about $40$--$80$ reversed spins per layer remain. Only then does one pair of sublattices lose its topological charge, layer by layer after the saddle point, while the remaining tube expands again. The barriers are $0.69$, $2.18$ and $3.20\,|J_1|$ for $N=1$, $3$ and $5$, i.e., $0.64$--$0.73\,|J_1|$ per layer and $4$--$11$ times the collapse barrier of a single tube; the monolayer value agrees with the $0.67$~meV reported for the interchained AFM skyrmion in Ref.~\cite{Aldarawsheh2023model}. The attraction between the two tubes thus translates directly into a higher thermal stability.

Near the crossover of Sec.~\ref{sec:chain}, a further low-energy process opens up: the transformation between the interchained and the concentric tube (Fig.~\ref{FIGchaingneb}b). At $|\Jp|=0.35\,|J_1|$, where the two states are nearly degenerate, the barriers are $0.42\,|J_1|$ from interchained to concentric and $0.29\,|J_1|$ back. At $|\Jp|=0.3\,|J_1|$ the energy rises monotonically along the path, consistent with the concentric tube being a saddle point there, and at $0.4\,|J_1|$ only $0.05\,|J_1|$ separates the interchained tube from the concentric one. Near the crossover, converting one state into the other is thus much easier than losing a tube.

At strong coupling the concentric tube is the lower of the two pair states, and we computed the path from it towards the single tube for $N=3$ and $5$ at $|\Jp|=0.5\,|J_1|$ and $|J_1|$ (Fig.~\ref{FIGchaingneb}c). The simultaneous and the sequential initial path again give the same barrier within $0.002\,|J_1|$. Unlike in the interchained tube, the two sublattice pairs cannot unwind separately: they share the same center, and the $J_1$ and $J_2$ bonds between the sublattices lock their radii, so that the texture shrinks as a whole. At the saddle point one pair loses its charge, and the remaining tube, with $12$--$15$ reversed spins per layer, is then already smaller than the saddle point of a single tube ($17$--$18$ spins for $N=3$, $|\Jp|=|J_1|$) and collapses as well. The minimum energy path therefore ends in the RW-AFM state, and a single tube could form only by a later nucleation. What matters is thus the collapse of the concentric tube as a whole, with barriers of $2.16$ and $6.33\,|J_1|$ for $N=3$ and $4.51$ and $16.09\,|J_1|$ for $N=5$ at $|\Jp|=0.5\,|J_1|$ and $|J_1|$, i.e., $0.7$--$3.2\,|J_1|$ per layer. For $N=3$ and $|\Jp|=|J_1|$ this is four times the collapse barrier of a single tube at the same coupling ($1.53\,|J_1|$). Although the collapse releases as much as $48\,|J_1|$ in this case, the concentric tube is a well-protected metastable state.

\section{Sublattice structure of single and two-skyrmion tubes}\label{app:sub}

\begin{figure*}[tbp]
\centering
\includegraphics[width=\textwidth]{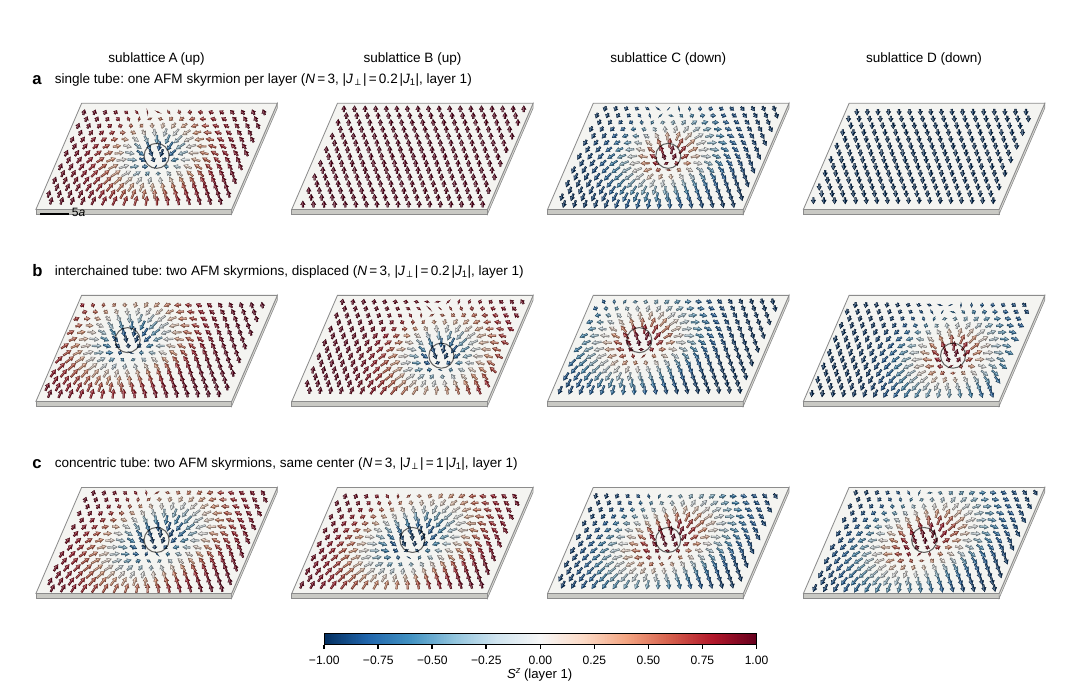}
\caption{\textbf{Sublattice structure of AFM skyrmion tubes} ($N=3$, $D_3=0.03\,|J_1|$, $K=0.024\,|J_1|$; layer 1). Each panel shows the spins of one of the four $J_3$ sublattices as arrows in an oblique view, colored by $S^z$ (red: up, blue: down); circles mark the core of each sublattice skyrmion. \textbf{a},~Single tube ($|J_\perp|=0.2\,|J_1|$): sublattices A and C carry one AFM skyrmion. \textbf{b},~Interchained tube ($|J_\perp|=0.2\,|J_1|$): the pairs (A, C) and (B, D) carry one AFM skyrmion each, with centers $12.8\,a$ apart. \textbf{c},~Concentric tube ($|J_\perp|=|J_1|$): both AFM skyrmions share the same center.}
\label{FIGsub}
\end{figure*}

With $J_3$, the RW-AFM state consists of four sublattices, two pointing up and two pointing down. Figure~\ref{FIGsub} resolves layer~1 of the three tube types of Sec.~\ref{sec:chain} into these sublattices. In the single tube [Fig.~\ref{FIGsub}a], one up (A) and one down (C) sublattice each carry a skyrmion around the same center ($37$ and $36$ reversed spins), while the other two remain collinear; together, the two interpenetrating sublattice skyrmions form the AFM skyrmion of Ref.~\cite{Aldarawsheh2023model}. A second AFM skyrmion in the same layer occupies the complementary pair (B, D). In the interchained tube [Fig.~\ref{FIGsub}b] the two pairs wind around centers $12.8\,a$ apart, so each AFM skyrmion keeps its own core, whereas in the concentric tube [Fig.~\ref{FIGsub}c] all four sublattices wind around the same center ($64$--$67$ reversed spins each).

The sublattice-resolved topological charge confirms this picture in all three layers: it is $\mp1$ on the wound up/down sublattices and $0$ on the others, and the four sublattice cores of the concentric tube lie within $0.1\,a$ of each other in every layer. In the staggered magnetization $n^z$ the concentric tube thus looks like a single, larger skyrmion, although it carries charges on all four sublattices instead of two. In the single and interchained tubes, the pair of sublattices that carries a given skyrmion alternates from layer to layer, as dictated by the interlayer registry.

\bibliography{references}
\end{document}